\documentclass[aps,prd,10pt,twocolumn,notitlepage,superscriptaddress,nofootinbib,numbers,floatfix]{revtex4-2}

\usepackage[utf8]{inputenc}
\usepackage[T1]{fontenc}
\usepackage{lmodern}
\usepackage{microtype}
\usepackage{amsmath,amssymb,amsfonts,mathrsfs}
\usepackage{bm}
\usepackage{graphicx}
\usepackage[dvipsnames]{xcolor}
\usepackage{etoolbox}
\usepackage{hyperref}
\hypersetup{colorlinks=true,citecolor=black,linkcolor=black,urlcolor=black,breaklinks=true}
\usepackage[capitalize]{cleveref}
\usepackage{tikz}
\usepackage{placeins}
\usepackage{lipsum}

\definecolor{lime}{HTML}{A6CE39}
\DeclareRobustCommand{\orcidicon}{%
  \begin{tikzpicture}
    \draw[lime, fill=lime] (0,0)
    circle [radius=0.16]
    node[white] {{\fontfamily{qag}\selectfont \tiny ID}};
    \draw[white, fill=white] (-0.0625,0.095)
    circle [radius=0.007];
  \end{tikzpicture}
  \hspace{-2mm}
}

\foreach \x in {A, ..., Z}{%
  \expandafter\xdef\csname orcid\x\endcsname{\noexpand\href{https://orcid.org/\csname orcidauthor\x\endcsname}{\noexpand\orcidicon}}
}

\newcommand\orcidJonathan{{\href{https://orcid.org/0000-0001-9291-0893}{\orcidicon}}}
\newcommand\orcidEdson{{\href{https://orcid.org/0000-0001-9929-5977}{\orcidicon}}}

\begin{document}

\title{Orientation-dependent photon return and optical appearance of asymmetric thin-shell wormholes with quantum-improved Schwarzschild exteriors}

\author{Jonathan A. Rebou\c{c}as\orcidJonathan\!\!}
\email{jalvesreboucas@ifce.edu.br}
\affiliation{Instituto Federal de Educa\c{c}\~ao, Ci\^encia e Tecnologia do Cear\'a (IFCE), Iguatu, CE, Brazil}

\author{Edson Otoniel\orcidEdson\!\!}
\email{edson.otoniel@ufca.edu.br}
\affiliation{Universidade Federal do Cariri (UFCA), Instituto de Forma\c{c}\~ao de Educadores - IFE,  R. Oleg\'ario Emidio de Araujo S/N, Brejo Santo - CE, 63.260-000 - Brazil}

\begin{abstract}
The geometry beyond a wormhole throat can change an accretion image at fixed observer exterior and disk. We construct static thin-shell wormholes by joining equal-mass exteriors using two proper-time prescriptions for asymptotically safe gravity and the classical Schwarzschild solution. The running of Newton's coupling shifts the photon spheres and rescales the impact parameter across the junction. At a junction radius of 2.42 in units of the common mass, the ordering of the optical barriers permits photon return for one orientation of each pair throughout the positive deformation ranges that admit seed horizons. For the imaging benchmark, stronger suppression of the coupling reduces the local critical impact and shifts the inner edge of stable circular motion inward. Holding the observer in that exterior and replacing its improved partner by Schwarzschild widens the return interval by a factor of about four while leaving the ordinary image contributions unchanged. We compute bolometric images from the first three equatorial crossings for three emissivity laws of an optically thin disk with circular and plunging gas. For face-on emission starting at the innermost stable circular orbit, the Schwarzschild partner yields two extra inner rings. With the improved partner, the image agrees with the matched black hole at the sampled resolution. Emission in the plunge and changes in inclination can reveal returned light at the same geometric thresholds. The inner intensity structure thus traces propagation through the opposite exterior even when the dominant radial brightness peak matches that of the black hole.
\end{abstract}

\maketitle

\section*{Introduction}\label{sec:introduction}

Two compact objects can produce a similar bright ring while bending strongly deflected light along very different paths. The Event Horizon Telescope (EHT) resolved annular emission around the central objects in M87 and the Milky Way, and repeated observations of M87 found a consistent ring diameter despite changes in the azimuthal brightness~\cite{EHT2019Event,EHT2022Sagittarius,EHT2024Persistent}. Interpreting the EHT rings geometrically requires assumptions about the distribution and motion of the emitting plasma. The role of those assumptions is apparent both in comparisons with relativistic accretion simulations and in metric tests based on the angular scale of the ring~\cite{EHT2019Event3,EHT2022Sagittarius4,Gralla2021Can} and in shadow tests of braneworld geometries with M87 and Sgr~A$^*$ data~\cite{Banerjee2020M87,Banerjee2022SgrA}. This distinction is especially important for compact objects that offer photon paths absent from a black-hole exterior.

The optical comparison begins with the geometry of the rays. In a static spherical black-hole spacetime with an unstable photon sphere, the critical impact marks the boundary between capture and escape, and rays close to that boundary can accumulate large deflection angles~\cite{Claudel2001Geometry,Bozza2002Gravitational,Tsukamoto2017Deflection,Perlick2022Calculating}. The photon-sphere radius admits theory-dependent bounds~\cite{Chakraborty2021PhotonOrbits}. A thin disk gives a direct image and successively more deflected images. The critical curve fixes an accumulation scale for the latter, while the radial emission profile determines which images carry appreciable intensity~\cite{Gralla2019Black,Johnson2020Universal,Chael2021Observing,daSilva2023Photon}. Relativistic thin-disk theory and early images of rotating emitters around a spherical black hole establish a further distinction between the local emission and the intensity received on the screen~\cite{Page1974Disk,Luminet1979Image}. The transfer from disk to observer includes both gravitational and motion-dependent frequency shifts, whose weights change with inclination~\cite{Cunningham1975Effects,Salehi2025Influence}.

Asymptotically safe gravity (ASG) provides a way to investigate how the scale dependence of the gravitational interaction affects these optical scales. Its defining hypothesis is an interacting ultraviolet fixed point of the renormalization group (RG) flow, with evidence from functional flow calculations and their extensions~\cite{Reuter1998,Souma1999Non,Bonanno2020Critical}. Proper-time flow equations offer another route to computing the scale dependence~\cite{Bonanno2005Proper}. The treatment of the running kinetic normalization distinguishes the two proper-time prescriptions considered here, schemes B and C, and changes the interpolation of Newton's coupling between high and low energies~\cite{BonannoOglialoroZappala2025,BonannoEtAl2025}. The resulting dependence on the coarse-graining prescription matters when the scale appearing in the flow is related to position in an effective spacetime.

That identification enters the geometry differently according to where the running is incorporated. A scale-dependent coupling can enter the action before variation~\cite{ReuterWeyer2004}, or the field equations can be improved directly, as in the construction of traversable wormholes in a Dekel--Zhao halo~\cite{Reboucas2026Quantum}. Quantum effective actions inferred from graviton correlation functions provide another approach to static spherical solutions~\cite{Pawlowski2024Effective}. In solution improvement the running coupling is inserted into a classical metric, so the exterior depends on both the flow and the rule that assigns a scale to each radius~\cite{BonannoReuter2000,Falls2012Black,Platania2019Dynamical,Chen2022Running,Alencar2026Improved}. We adopt the effective Schwarzschild exteriors derived by Muniz \textit{et al.} from schemes B and C using the infrared identification of scale~\cite{Muniz2026}. We denote unmodified Schwarzschild by S. The two improvements have the same asymptotic mass as S at fixed mass parameter, and their lapses differ at finite radius.

Studies of ASG-inspired black-hole images have traced changes in the shadow and higher-order lensing features to the radial dependence of the effective geometry~\cite{Held2019Asymptotic,Eichhorn2021Locality,Lu2019Weak}. Thin-disk studies probe several consequences of a change in the seed geometry, including shifts in the gas orbits, the emitted flux and the spectrum seen by distant observers~\cite{Zuluaga2021Accretion,Li2024Shadow,Urmanov2025Observational}. Calculations using other effective quantum geometries also show why comparison at the level of the critical curve and comparison at the level of the brightness can give different results~\cite{Peng2021Influence,Chen2025Shadows,Eichhorn2023Universal}. The choice of photon propagation law matters in this comparison. In nonlinear electrodynamics, for instance, electromagnetic characteristics can have their own limiting optical scale even when the spacetime metric tends to Schwarzschild~\cite{Reboucas2026Hyperbolic}. Here the improvement acts through the background metric and light follows its null geodesics.

A traversable throat permits photons to probe a second exterior~\cite{Morris1988Wormholes}. ASG has been applied to smooth wormholes using curvature scales to set the running~\cite{Alencar2021Schwarzschild,Alencar2021Ellis}. Shadow calculations in a Dekel--Zhao halo and in a wormhole supported by a Casimir source with gravitational memory illustrate the sensitivity of this observable to the effective geometry~\cite{Reboucas2026Quantum,Reboucas2026Traversable}. A thin-shell construction gives direct control of the two geometries by joining the retained regions across a common surface~\cite{Israel1966,Visser1989Traversable,Forghani2018Asymmetric}. Radial stability depends on the response of the shell stresses to a displacement and must be assessed separately from the light propagation on a static junction~\cite{Poisson1995Thin,Garcia2012Generic,Tsukamoto2021Linearization}. For a transparent static throat, continuity of the locally measured photon frequency and angular momentum relates the impact parameters defined at the two infinities. In asymmetric junctions the far-side optical barrier can then turn a ray that has already crossed the throat. Studies of joined classical exteriors established the resulting orientation dependence of critical curves and the extra image branches that a thin disk can illuminate~\cite{Wang2020Novel,Wielgus2020Reflection,Peng2021Observational,Shaikh2019Strong}.

Hayward and Bardeen exteriors give examples in which regular seed geometries change the image branches associated with cross-throat paths~\cite{Guo2023Optical,He2024Observational}. Ray tracing in Palatini gravity shows how illumination on the two sides of an asymmetric shell contributes to distinct families of rings~\cite{Macedo2026Multiphoton}. In polymer geometries a one-sided quintessence term can move the returned branches at fixed masses and fixed observer exterior~\cite{Reboucas2026Optical2}. A separate calculation for nearly symmetric Schwarzschild junctions shows that the available impact interval can shrink while the winding of returning rays grows, with disk crossings determined by the phase on the emitting side~\cite{Reboucas2026Strong}. For symmetric throats, complementary studies have used illumination on one or both sides to track which image orders are changed by transmission and by the removal of the inner emitting region~\cite{Zhong2026Symmetric,Reboucas2026Junction,Reboucas2026Thin,Reboucas2026Optical}.

Chen \textit{et al.} obtained additional thin-disk rings by joining unequal masses within a single RG-improved family~\cite{Chen2024Additional}. Their lapse has the form of scheme C when the inverse-cubic term in the coupling denominator is removed. Rebou\c{c}as and Otoniel studied reflection-symmetric B and C junctions supported by Chaplygin gases~\cite{ReboucasOtoniel2026Chaplygin}. The equal-mass asymmetric junctions below isolate changes of the improvement prescription from mass asymmetry, while enabling comparisons with the same observer exterior and gas. In regularized string-cloud junctions, the shape of the emitting support and the viewing angle already proved important for whether such returns are illuminated~\cite{Muniz2026Regularized,Zhong2026Asymmetric}.

We examine that question by joining B to C and each improved exterior to S, considering both observer orientations. The first member of each ordered pair is the observer's exterior. At equal masses the zero-deformation limit gives a common symmetric S--S geometry. Using the null potentials on the retained domains, we determine the conditions for return even when an observer-side photon sphere has been removed by the cut. At the throat used for the numerical comparisons, the ordered pairs C--B, B--S and C--S admit return at positive deformation in their respective horizon domains, and the reverse orientations have no return interval.

Orbit numbers and equatorial transfer functions track the phase and disk crossings of these trajectories. A one-sided, optically thin disk then gives a direct test of their visibility. We calculate bolometric intensity for three emission profiles with different inner supports, allowing circular gas motion down to the innermost stable circular orbit (ISCO) and geodesic plunge where emission extends inside it. We use isolated black-hole seeds as controls and compare C--B with C--S at fixed observer exterior and disk. For the sampled face-on configuration where the disk begins at the ISCO, the first three crossings give two inner features in C--S while the returned rays of C--B add no light through those crossings. At high inclination, the shifted intersections can illuminate the C--B return. Thus an open return window identifies where the far exterior can affect an image, and the disk support and frequency shifts determine the resulting intensity.

This paper is organized as follows. Section~\ref{sec:asg} describes the ASG running and the two proper-time prescriptions, and Sec.~\ref{sec:seeds} introduces the seed metrics and their horizons. Section~\ref{sec:matching} specifies the transparent junction and the optical matching. Section~\ref{sec:null} derives the critical scales and determines the orientations that permit photon return. Section~\ref{sec:photon-paths} develops the orbital phases and equatorial transfer functions. Section~\ref{sec:optical-observables} presents the emission laws and the face-on and inclined images. Appendix~\ref{app:inclined-disks} gives complementary inclined comparisons.

\section{Asymptotically safe gravity and running prescriptions}\label{sec:asg}

In ASG, an interacting fixed point of the RG flow controls the high-energy scaling of the effective gravitational couplings~\cite{Reuter1998}. The RG flow describes how the effective dynamics of the metric changes as quantum fluctuations are integrated out. Natural units set the light speed $c$ and the reduced Planck constant $\hbar$ to unity. In the four-dimensional Einstein--Hilbert truncation, the dimensionless couplings associated with Newton's constant and the cosmological coefficient are
\begin{equation}
 g(k)=k^2G(k),\qquad \lambda(k)=\frac{\Lambda(k)}{k^2}.
 \label{eq:running-couplings}
\end{equation}
Here $k>0$ is the coarse-graining momentum, $G(k)$ has dimensions of length squared, and $\Lambda(k)$ has dimensions of inverse length squared. Both $g(k)$ and $\lambda(k)$ are dimensionless. The logarithmic derivative of $g$ follows from its canonical scaling and the anomalous dimension $\eta_N=k\,\partial_k\ln G$,
\begin{equation}
 k\,\partial_k g=(2+\eta_N)g .
 \label{eq:newton-flow}
\end{equation}
At an interacting fixed point with $g=g_*\ne0$, this equation implies $\eta_N=-2$ and $G(k)\sim g_*/k^2$ in the ultraviolet (UV). A finite number of relevant directions at the full fixed point would leave a finite number of independent inputs for the flow. In the infrared (IR), the trajectories of interest recover a finite Newton coupling $G_0$. The two limits refer to different scales of the same fluctuating metric field.

The proper-time formulations considered here use two prescriptions for suppressing metric fluctuations at the running cutoff~\cite{BonannoOglialoroZappala2025,BonannoEtAl2025}. In scheme B, differentiating the running kinetic normalization contributes an extra term to the regulator insertion. Scheme C differentiates only the explicit cutoff dependence in that insertion. The two schemes share the fixed-point scaling of \cref{eq:newton-flow} and give distinct interpolations between the IR and UV limits of the truncated flow.

For prescription $X$, let $g_{*,X}>0$ be the fixed-point coordinate and $k_X(r)$ the scale assigned to the areal radius $r$. The dimensionless argument $y_X$ is defined by
\begin{equation}
 y_X=k_X(r)\sqrt{\frac{G_0}{g_{*,X}}}
     =\frac{\ell}{\mathcal D(r)} ,
 \label{eq:scaled-cutoff}
\end{equation}
where $\mathcal D(r)>0$ is a length based on proper distance and $\ell\geq0$ sets the deformation amplitude. For the reduced Newton flow at vanishing cosmological coefficient, with $G_0=G_X(0)$, the ratios $\mathcal G_X(y_X)=G_X(k_X)/G_0$ are~\cite{BonannoEtAl2025,Muniz2026}
\begin{align}
 \mathcal G_{\mathrm B}(y_{\mathrm B})
 &=\left(\frac{y_{\mathrm B}^2}{2}
            +\sqrt{1+\frac{y_{\mathrm B}^4}{4}}\right)^{-1},
 \label{eq:running-B}\\
 \mathcal G_{\mathrm C}(y_{\mathrm C})
 &=\frac{1}{1+y_{\mathrm C}^2}.
 \label{eq:running-C}
\end{align}
At small $y_X$, the leading suppressions of $G_X/G_0$ are $y_{\rm B}^2/2$ and $y_{\rm C}^2$, respectively. At large $y_X$, both ratios scale as $y_X^{-2}$. Comparing at the same $\ell$ therefore compares two effective metrics at a common deformation length. Identifying the microscopic momentum in the two prescriptions would also require specifying their fixed-point coordinates.

There are several ways to incorporate the ASG running in a spacetime. Improvement at the level of the action introduces spacetime-dependent couplings before variation and generates derivative terms in the equations of motion~\cite{ReuterWeyer2004}. At the level of the field equations the running is prescribed directly in the equations, which must then satisfy the contracted Bianchi identity. In solution improvement the coupling is inserted into a specified classical geometry~\cite{BonannoReuter2000,Muniz2026}. We use the latter prescription with $\mathcal D(r)\simeq r$ in the IR and take $\mathcal D(r)=r$ in the effective exterior model. The resulting curvature encodes the running of $G_X$ through the lapse. Its dependence on B or C measures the sensitivity of this effective construction to the proper-time prescription.

\section{Seed metrics and horizon structure}\label{sec:seeds}

The exteriors are static and spherically symmetric. With $t$ the Killing time normalized at infinity, the spacetime interval is
\begin{equation}
 ds_X^2=-f_X(r)\,dt^2+\frac{dr^2}{f_X(r)}+r^2d\Omega^2 ,
 \label{eq:metric}
\end{equation}
where $d\Omega^2=d\theta^2+\sin^2\theta\,d\phi^2$ is the unit-sphere metric in polar angle $\theta$ and azimuth $\phi$. The metric has signature $(-,+,+,+)$ and its dimensionless lapse $f_X$ approaches unity at large $r$.

Let $m>0$ be the physical seed mass and $M=G_0m$ the corresponding geometric mass. Inserting the running coupling into the Schwarzschild lapse then gives
\begin{equation}
 f_X(r)=1-\frac{2M}{r}\,\mathcal G_X(\ell/r).
 \label{eq:improvement}
\end{equation}
For the mass-normalized radius $x=r/M$ and deformation $q=\ell/M$, the two lapses are~\cite{Muniz2026}
\begin{align}
 f_{\mathrm B}(r)&=1-\frac{4x}{q^2+\sqrt{4x^4+q^4}},\label{eq:lapse-B}\\
 f_{\mathrm C}(r)&=1-\frac{2x}{x^2+q^2}.\label{eq:lapse-C}
\end{align}
Both deformed families tend continuously to the S lapse,
\begin{equation}
 f_{\mathrm S}(r)=1-\frac{2M}{r}
 \label{eq:classical-lapse}
\end{equation}
as $\ell$ tends to zero. The first deviations at large $r$ are $M\ell^2/r^3$ in B and twice that value in C. The coefficient of $1/r$ is identical at fixed $M$, so the comparison fixes the mass measured at infinity while changing the radial profile of the lapse.

Let $r_{+,X}$ be the outer seed horizon and $r_{-,X}$ the inner horizon when present, with reduced radii $x_{\pm,X}=r_{\pm,X}/M$. For C, the two roots at $0<q\leq1$ are
\begin{equation}
 r_{\pm,\mathrm C}=M\pm\sqrt{M^2-\ell^2}.
 \label{eq:C-horizons}
\end{equation}
For B, the positive physical roots satisfy
\begin{equation}
 r^3-4M^2r+2M\ell^2=0,\qquad 4Mr\geq\ell^2 .
 \label{eq:B-horizons}
\end{equation}
The inequality retains the sign of the unsquared horizon equation. In reduced coordinates the cubic gives $q^2=2x-x^3/2$, which reaches its maximum at $x=2/\sqrt{3}$. The discriminant of \cref{eq:C-horizons} vanishes at $q=1$. Thus a positive seed horizon exists precisely for $0\leq q\leq q_{{\rm ext},X}$, where $q_{{\rm ext},\mathrm B}=\sqrt{8/(3\sqrt{3})}$ and $q_{{\rm ext},\mathrm C}=1$. The outer horizon decreases from $2M$ to the extremal radius, $2M/\sqrt{3}$ in B and $M$ in C. The corresponding optical scales are given in \cref{tab:seed-scales}.

In the formal extension to $r=0$ at fixed $\ell>0$, both lapses approach unity with the same linear term $-2Mr/\ell^2$. The curvature still diverges. Let $R_{\alpha\beta\gamma\delta}$ be the spacetime Riemann tensor, with Greek indices running over the four coordinates. The Kretschmann invariant $\mathcal K=R_{\alpha\beta\gamma\delta}R^{\alpha\beta\gamma\delta}$ has the leading behavior
\begin{equation}
 \mathcal K\sim\frac{32M^2}{\ell^4r^2}
 \qquad (r\to0,\ \ell>0).
 \label{eq:core}
\end{equation}
This follows from the terms $(1-f_X)^2/r^4$ and $(f_X')^2/r^2$ in the curvature of \cref{eq:metric}, where a prime denotes an areal-radius derivative~\cite{Muniz2026}. The central limit probes the formal continuation of the IR scale identification. The wormhole is assembled solely from the regions outside the outer horizons.

\section{Asymmetric shell matching and optical domain}\label{sec:matching}

Assign a prescription $X_i\in\{\mathrm B,\mathrm C,\mathrm S\}$, a geometric mass $M_i$, and a deformation length $\ell_i$ to each exterior $i=1,2$, with $q_i=\ell_i/M_i$. Let $f_i$ denote the corresponding lapse in its own coordinates $(t_i,r_i)$. The junction hypersurface $\Sigma$ is obtained by identifying the two spheres of areal radius $R$ and retaining the exterior of each sphere:
\begin{equation}
 r_i\geq R,\qquad
 R>\max(r_{+,1},r_{+,2}) .
 \label{eq:static-domain}
\end{equation}
The horizons in this condition are those of the individual seeds. The strict inequality ensures that the throat is timelike and that both exterior lapses are positive on the retained domains. With the angular coordinates identified, the matching of the induced metrics gives
\begin{equation}
 ds_{\Sigma}^{2}=-d\tau^2+R^2d\Omega^2,\qquad
 d\tau=\sqrt{f_i(R)}\,dt_i .
 \label{eq:induced}
\end{equation}
Here $\tau$ is proper time on the shell. Each Killing time is normalized at its own infinity, and the induced time fixes their relative normalization at $R$.

The static layer can be described by Israel's junction law with the constant coupling $G_0$, treating the prescribed metrics as effective bulk geometries~\cite{Israel1966}. The unit normals pointing from $\Sigma$ into each retained region have radial components $\sqrt{f_i(R)}$. The angular extrinsic curvature in each outward orientation is therefore $\sqrt{f_i(R)}/R$, while the time component in the proper-time frame is $f_i'(R)/(2\sqrt{f_i(R)})$. The jumps are the sums of the respective outward components. The surface energy density $\sigma$ is
\begin{equation}
 \sigma=-\frac{\sqrt{f_1(R)}+\sqrt{f_2(R)}}{4\pi G_0 R}.
 \label{eq:surface-density}
\end{equation}
The isotropic surface pressure $p$ is
\begin{equation}
 p=\frac{1}{8\pi G_0}\sum_{i=1}^2
 \left(\frac{f_i'(R)}{2\sqrt{f_i(R)}}+\frac{\sqrt{f_i(R)}}{R}\right).
 \label{eq:surface-pressure}
\end{equation}
Both stresses have dimensions of inverse length cubed in the units of \cref{sec:asg}. The negative sign of $\sigma$ follows from the increase in areal radius away from the shell on both sides. The layer is treated as static and transparent in the optical calculation.

Let $E_i>0$ be the photon energy associated with the Killing time $t_i$, and $L\geq0$ its total angular momentum. With vacuum propagation and no photon interaction localized on the shell, the frequency and tangential momentum in the shell frame match across $\Sigma$~\cite{Zhong2026Asymmetric}.
\begin{equation}
 \frac{E_1}{\sqrt{f_1(R)}}=\frac{E_2}{\sqrt{f_2(R)}} ,
 \qquad L\ \text{is continuous}.
 \label{eq:photon-matching}
\end{equation}
The coordinate energies differ by the normalization of the static frames. Defining the impact parameter $b_i=L/E_i$, the map into the impact convention of side 1 is
\begin{equation}
 b_1=Zb_2,\qquad Z=\sqrt{\frac{f_2(R)}{f_1(R)}} .
 \label{eq:impact-matching}
\end{equation}
The dimensionless factor $Z$ is inverted when the observer is moved to the other exterior.

For the pair $X_1$--$X_2$, we place the observer at the asymptotic end of side 1. We compare B--C, B--S, and C--S in both orientations at equal masses. In the numerical comparisons the common mass is the unit of length, $M_1=M_2=M=1$. The deformation of the exterior labeled $X$ is $q_X$. In B--C we set $q_{\rm B}=q_{\rm C}=q$, so the lower of the two extremal deformations sets the upper bound on $q$. In pairs with S, $q_{\rm S}=0$ and the full horizon interval of the deformed side is available. The throat must satisfy \cref{eq:static-domain} throughout each interval. Setting $q_1=q_2=0$ in any pairing gives the same reflection-symmetric S--S control at fixed $M$ and $R$, since both lapses reduce to \cref{eq:classical-lapse}.

\section{Null geodesics and critical structure}\label{sec:null}

A null ray may be taken in an equatorial plane by spherical symmetry. With affine parameter $\upsilon$ normalized so that $E_i=f_i\,dt_i/d\upsilon$ and $L=r_i^2d\phi/d\upsilon$, the null constraint in \cref{eq:metric} gives
\begin{equation}
 \left(\frac{dr_i}{d\upsilon}\right)^2
   =E_i^2\big[1-b_i^2 V_i(r_i)\big],\qquad
 V_i(r_i)=\frac{f_i(r_i)}{r_i^2}.
 \label{eq:null-radial}
\end{equation}
For photon momentum in inverse-length units, $\upsilon$ has dimensions of length squared. The radial potential $V_i$ has dimensions of inverse length squared. The bracket must be nonnegative along the trajectory, and its simple zeros give turning points.

The radius $r_{{\rm ph},i}$ of an unstable circular null orbit satisfies
\begin{equation}
 r_{{\rm ph},i} f_i'(r_{{\rm ph},i})=2f_i(r_{{\rm ph},i}),
 \qquad V_i''(r_{{\rm ph},i})<0 .
 \label{eq:photon-sphere}
\end{equation}
For the deformed seeds, set $w=q^2/x^2$ and let $n_X=d\ln\mathcal G_X(\sqrt w)/d\ln x$ at fixed $q$. The logarithmic slopes are $n_{\rm B}=2w/\sqrt{4+w^2}$ and $n_{\rm C}=2w/(1+w)$. The stationary condition in \cref{eq:photon-sphere} becomes $q=P_X(w)$, where
\begin{equation}
 P_X(w)=\sqrt w\,\mathcal G_X(\sqrt w)[3-n_X(w)].
 \label{eq:photon-order-function}
\end{equation}
In the outer static region, $n_X$ increases with $w$ from zero up to at most unity. The sign of $dP_X/dw$ is that of $3-6n_X+n_X^2+n_X^3/2$ for B and $3-6n_X+2n_X^2$ for C. Both expressions decrease on $0\leq n_X\leq1$, so $P_X$ rises from zero and has at most one maximum before the horizon. At a simple horizon $P_X>q$, while at extremality $P_X=q$ on the descending branch. The crossing on the rising branch gives the unique exterior maximum of the potential.

The reduced photon radius is $x_{{\rm ph},X}=r_{{\rm ph},X}/M$. For $q>0$ the factor $\mathcal G_X(\sqrt w)(3-n_X)$ is greater than two at $x=2$ and less than three at $x=3$, placing the photon sphere in $2<x_{{\rm ph},X}<3$. The factor decreases at fixed $x$ as $q$ increases, so the photon sphere moves inward from $3M$ toward the corresponding extremal value.

The critical impact of a seed photon sphere is
\begin{equation}
 b_{{\rm c},i}=V_i(r_{{\rm ph},i})^{-1/2}.
 \label{eq:photon-impact}
\end{equation}
The lapse increases with $q$ at fixed exterior radius, so the potential maximum increases and $b_{\rm c}$ decreases. \Cref{tab:seed-scales} gives the ranges across the complete horizon domains. At fixed $M$, C reaches smaller photon radii and critical impacts than B does over its own horizon domain. The orbit belongs to the joined spacetime when its radius lies strictly outside the throat.

\begin{table}[!t]
\caption{Outer horizon radius, photon-sphere radius, and critical impact for $M=1$ over the full interval with a seed horizon. In B and C the smallest radii and impact occur at extremality, and the largest at $q=0$.}
\label{tab:seed-scales}
\centering
\setlength{\tabcolsep}{2.5pt}
\begin{ruledtabular}
\begin{tabular}{lcccc}
Seed & $q$ & $r_+$ & $r_{\rm ph}$ & $b_{\rm c}$ \\
\hline
S & $0$ & $2$ & $3$ & $5.1962$ \\
B & $[0,1.24080648]$ & $[1.1547,2]$ & $[2.3887,3]$ & $[4.6133,5.1962]$ \\
C & $[0,1]$ & $[1,2]$ & $[2.2056,3]$ & $[4.4304,5.1962]$ \\
\end{tabular}
\end{ruledtabular}
\end{table}

\subsection{Barriers on the retained exteriors}\label{subsec:barriers}

\begin{table*}[!t]
\caption{Impact thresholds and return widths for $M_1=M_2=1$ and $R=2.42$. The observer is on the first side. Each row covers the horizon interval of the pair, with $q=0$ listed as S--S. Numerical bounds are rounded and include the limit $q\to0^+$.}
\label{tab:barriers}
\centering
\begin{ruledtabular}
\begin{tabular}{lccccc}
Pair & $q$ & $Z$ & $b_{*,1}$ & $b_{*,2}^{(1)}$ & $\Delta b$ \\
\hline
S--S & $0$ & $1$ & $5.1962$ & $5.1962$ & $0$ \\
\hline
C--B & $(0,1]$ & $0.9054$--$1.0000$ & $4.4625$--$5.1962$ & $4.4018$--$5.1962$ & $0$--$0.1655$ \\
B--C & $(0,1]$ & $1.0000$--$1.1044$ & $4.8615$--$5.1962$ & $4.9285$--$5.2566$ & $0$ \\
B--S & $(0,1.24080648]$ & $0.7943$--$1.0000$ & $4.6141$--$5.1962$ & $4.1273$--$5.1962$ & $0$--$0.4921$ \\
S--B & $(0,1.24080648]$ & $1.0000$--$1.2590$ & $5.1962$ & $5.1962$--$5.8090$ & $0$ \\
C--S & $(0,1]$ & $0.7682$--$1.0000$ & $4.4625$--$5.1962$ & $3.9917$--$5.1962$ & $0$--$0.4904$ \\
S--C & $(0,1]$ & $1.0000$--$1.3017$ & $5.1962$ & $5.1962$--$5.8090$ & $0$ \\
\end{tabular}
\end{ruledtabular}
\end{table*}

Inserting \cref{eq:impact-matching} into the side-2 radial equation expresses its potential in the observer's impact convention,
\begin{equation}
 V_2^{(1)}(r_2)=\frac{V_2(r_2)}{Z^2}.
 \label{eq:mapped-potential}
\end{equation}
The potentials written in this convention meet at the throat, $V_2^{(1)}(R)=V_1(R)$. Their maxima can differ although the values at the cut agree. With the masses, throat radius and running parameters of Fig.~2 in Ref.~\cite{Chen2024Additional}, the same convention gives observer-frame thresholds $b_{{\rm c},1}\simeq5.13527M_1$ and $Zb_{{\rm c},2}\simeq3.89905M_1$, reproducing the two bounds of their return interval.

Let $U_i=\max_{r_i\geq R}V_i(r_i)$ be the maximum of the intrinsic potential on the retained region. In terms of the impact on side 1, the two barriers give
\begin{equation}
 b_{*,1}=U_1^{-1/2},\qquad
 b_{*,2}^{(1)}=Z\,U_2^{-1/2}.
 \label{eq:thresholds}
\end{equation}
When $R<r_{{\rm ph},i}$, the maximum is attained at the photon sphere. When the sphere is cut away and the potential decreases outward from the shell, the maximum occurs at $R$ and its local tangent impact is
\begin{equation}
 b_{R,i}=\frac{R}{\sqrt{f_i(R)}} .
 \label{eq:threshold-at-cut}
\end{equation}
This threshold comes from a radial turning condition at the cut. The common potential value there implies $Zb_{R,2}=b_{R,1}$.

An incoming ray with $b_1>b_{*,1}$ is scattered within the observer's exterior. A ray with $b_1<\min(b_{*,1},b_{*,2}^{(1)})$ traverses both barriers and reaches the opposite exterior. If $b_{*,2}^{(1)}<b_1<b_{*,1}$, the ray crosses the shell, turns in side 2, and crosses back. When both photon spheres are retained, these bounds reduce to $Zb_{{\rm c},2}<b_1<b_{{\rm c},1}$~\cite{Peng2021Observational,Chen2024Additional,Zhong2026Asymmetric}. The width of the returned interval is
\begin{equation}
 \Delta b=\max\big(0,\,b_{*,1}-b_{*,2}^{(1)}\big).
 \label{eq:return-window}
\end{equation}
The equalities at either threshold are treated as limiting trajectories.

\subsection{Deformation ranges and orientation of photon return}\label{subsec:results}

The barrier ordering depends on how much each potential rises above its value at the cut. Let $\Pi_i=U_i/V_i(R)$ denote this dimensionless rise factor. The matched potentials coincide at $R$, so \cref{eq:thresholds,eq:return-window} give a return window precisely when $\Pi_2>\Pi_1$. If $f_1(r)/f_2(r)$ decreases with $r$ on the common exterior, then $V_1(r)/V_1(R)<V_2(r)/V_2(R)$ for every $r>R$. If side 2 retains its photon sphere, $\Pi_2>1$. In that case the first normalized maximum is either unity at the throat or is exceeded by the second normalized potential at the radius of the first maximum. Once side 2 is cut at or outside its photon sphere, both maxima are attained at the throat and the return window closes.

For B--S and C--S, the ratio $f_X/f_{\rm S}$ decreases at $x>2$. Its excess above unity is $2[1-\mathcal G_X(\sqrt w)]/(x-2)$ by \cref{eq:improvement,eq:classical-lapse}. The numerator decreases outward and the denominator increases. Thus the returned family exists with the observer in B or C for $2<R/M<3$ throughout the positive deformation range with a seed horizon.

For B and C at a common $0<q\leq1$, the couplings obey $\mathcal G_{\rm C}<\mathcal G_{\rm B}$ at every $w>0$. Hence $f_{\rm C}>f_{\rm B}$ and the B outer horizon lies farther out. Its radius satisfies $x_{+,\mathrm B}>5/3$ by \cref{eq:B-horizons}, so $w<9/25$ in the common exterior. In that interval the derivative of $\mathcal G_{\rm B}(\sqrt w)-\mathcal G_{\rm C}(\sqrt w)$ with respect to $w$ is
\begin{equation}
 \frac{1}{(1+w)^2}-\frac12+\frac{w}{2\sqrt{4+w^2}}>0 .
 \label{eq:coupling-order}
\end{equation}
The difference therefore decreases outward, while $x f_{\rm B}$ increases since $f_{\rm B}>0$ and $n_{\rm B}<1$. The excess $f_{\rm C}/f_{\rm B}-1=2(\mathcal G_{\rm B}-\mathcal G_{\rm C})/(x f_{\rm B})$ decreases with $r$. At the B photon sphere the C potential is already decreasing, which places the C sphere inside the B sphere. With C on the observer side, rays can return for every $x_{+,\mathrm B}<R/M<x_{{\rm ph},\mathrm B}$. In this interval the C photon sphere may lie on either side of the cut.

At $M=1$ and $R=2.42$, the throat lies outside every outer horizon in \cref{tab:seed-scales}. The matched B--C pair and the C--S pair can therefore be followed up to $q=1$, the extremal deformation of C. The B--S pair extends to the B extremal value, $q_{{\rm ext},\rm B}\simeq1.24080648$. The extrema in \cref{tab:barriers} are taken over these full intervals, using the tangent impact in \cref{eq:threshold-at-cut} whenever a seed photon sphere lies at or inside the throat.

The barrier ordering gives $\Delta b>0$ in C--B, B--S, and C--S throughout their respective positive deformation intervals, and $\Delta b=0$ in the reverse orientations. The three orientations that admit return share the domain $0<q\leq1$ and approach the same S--S limit at $q=0$. The far-side photon sphere stays outside the throat even at the upper bounds, where $r_{{\rm ph},\rm B}\simeq2.6654$ in C--B and $r_{{\rm ph},\rm S}=3$ in B--S and C--S. This turning barrier allows return when the observer-side threshold is set by the cut.

\begin{figure*}[!t]
 \centering
 \begin{minipage}{\textwidth}
  \centering
  \includegraphics[width=\linewidth]{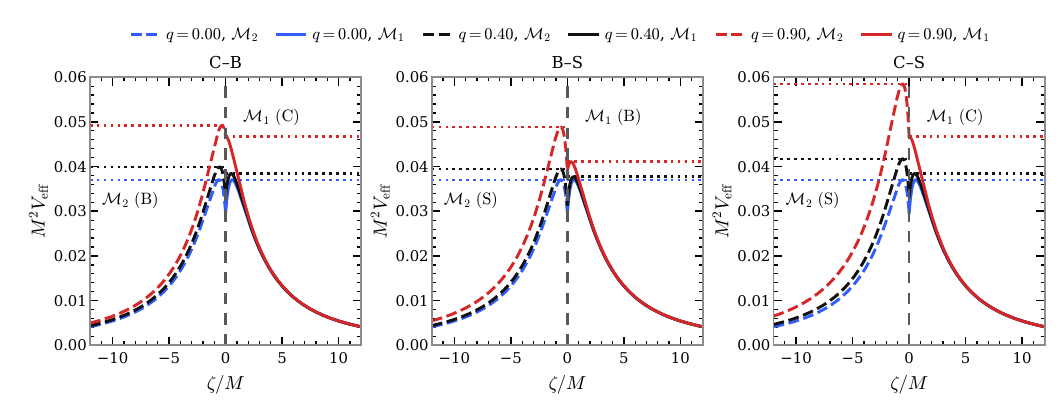}
  \caption{Matched null effective potentials for C--B, B--S, and C--S at $M_1=M_2=1$ and $R=2.42$, with $q=0$, $0.40$, and $0.90$ in each panel. The signed areal offset $\zeta$ is $r_1-R$ on the observer's exterior $\mathcal M_1$ and $R-r_2$ on the opposite exterior $\mathcal M_2$. The abscissa is $\zeta/M$, with the throat at zero. The ordinate $M^2V_{\rm eff}$ is $M^2V_1$ on $\mathcal M_1$ (solid) and $M^2V_2^{(1)}$ on $\mathcal M_2$ (dashed). Horizontal dotted segments mark the maxima of the respective profiles.}
  \label{fig:matched-potentials}
 \end{minipage}
\end{figure*}

At $q=0$, all three panels of \cref{fig:matched-potentials} reduce to the same S--S profile. The two barriers are mirror images with height $M^2V_{\rm eff}=1/27$ at $r_i=3M$. At positive $q$, the ASG running in \cref{eq:running-B,eq:running-C} suppresses the Newton coupling and raises the lapse of each quantum-improved seed through \cref{eq:improvement}. Both prescriptions shift the observer-side maximum toward the throat, with the larger shift in C. At $q=0.90$, its radius is $2.7405M$ in B--S and $2.4233M$ in C--B and C--S, reproducing the seed radii in Table~I of Ref.~\cite{ReboucasOtoniel2026Chaplygin}. The two C profiles on the observer's exterior coincide at each sampled deformation because this exterior has the same lapse and cut in both pairings.

In B--S and C--S, the Schwarzschild photon sphere stays at $3M$. Its plotted barrier rises because the improvement of the observer's lapse lowers $Z$ and hence increases the multiplier $1/Z^2$ in \cref{eq:mapped-potential}. Scheme C raises the lapse at the throat more than B at the same $q$, so C--S has the higher mapped Schwarzschild barrier. In C--B, the running changes the intrinsic potential on each side, and the B barrier also acquires the junction factor. At the two positive deformations shown, the far-side barrier is higher in C--B than in B--S. The observer-side barrier is higher as well. With both thresholds expressed in impact space, \cref{eq:thresholds,eq:return-window} give the widest return window in C--S, followed by B--S and C--B at these two deformations.

In C--B the return width peaks at $\Delta b\simeq0.1655$ near $q=0.7069$. At $q=0.90$ the widths in C--B, B--S, and C--S are approximately $0.1151$, $0.4078$, and $0.4877$, respectively. At this deformation a ray with $b_1=4.56$ returns in C--B and is transmitted in B--C. The symmetric B and C junctions of Ref.~\cite{ReboucasOtoniel2026Chaplygin} have only one transmission threshold for each geometry, set by the photon sphere or by the cut as the throat is moved outward. The same retained-maximum prescription here yields distinct thresholds when the opposite exterior retains a higher matched barrier.

\section{Null-ray winding and equatorial transfer}\label{sec:photon-paths}

\subsection{Angular advance along the radial branches}\label{subsec:angular-winding}

The impact intervals of \cref{subsec:barriers} identify which exteriors a photon can traverse. For an asymptotic observer on $\mathcal M_1$, the angular information along that path determines where the ray can intersect an equatorial source. Let $\Phi$ denote the accumulated angle in the ray plane, with $\Phi=0$ at the observer's infinity. We use the inverse radii $u_i=1/r_i$ and $u_R=1/R$. From \cref{eq:null-radial}, a monotone radial leg with ordered endpoints $u_{\rm a}<u_{\rm b}$ contributes
\begin{equation}
 \mathcal J_i(u_{\rm a},u_{\rm b};b_i)
 =\int_{u_{\rm a}}^{u_{\rm b}}
 \frac{du}{\sqrt{b_i^{-2}-u^2 f_i(1/u)}} .
 \label{eq:leg-phase}
\end{equation}
Here $u$ has dimensions of inverse length, and the arguments are ordered to give positive angular advance on both inward and outward legs. The local impact in $\mathcal M_2$ is fixed by \cref{eq:impact-matching}. A turning radius $r_{t,i}$ has inverse radius $u_{t,i}=1/r_{t,i}$ at a zero of the radicand. The physical root is the first one reached along the radial leg. The radial ray is obtained as the $b_1\to0$ limit and has zero angular advance.

For scattering in $\mathcal M_1$, the full advance is $\Phi_{\rm sc}=2\mathcal J_1(0,u_{t,1};b_1)$, with $u_{t,1}<u_R$. For a ray reaching the shell, the first encounter occurs at $A_1=\mathcal J_1(0,u_R;b_1)$. A transmitted ray then accumulates $\mathcal J_2(0,u_R;b_2)$ on its outward leg to the other infinity. A returned ray turns on the throat side of the far potential barrier, with a round-trip advance $\Phi_{2,\rm rt}=2\mathcal J_2(u_{t,2},u_R;b_2)$ in $\mathcal M_2$. Continuity of the angular position at the shell makes the total advance the sum over these legs.

We use $n_1=\Phi_{\rm sc}/(2\pi)$ on scattered trajectories and $n_1=A_1/(2\pi)$ on rays that reach the throat. On the return interval, the orbit numbers at re-entry and at escape to the observer's infinity are
\begin{equation}
 n_2=\frac{A_1+\Phi_{2,\rm rt}}{2\pi},\qquad
 n_3=n_2+\frac{A_1}{2\pi}.
 \label{eq:winding-returned}
\end{equation}
The two $\mathcal M_1$ legs accumulate the same angle by radial reversal, so $n_3>n_2$ for a returned ray with positive impact. The numbers count angular advance in units of a full turn. The total winding of a transmitted trajectory is the sum of its two shell-to-infinity advances divided by $2\pi$.

The angular integral depends on how the radial factor vanishes. At a simple turning point it behaves locally as the integral of an inverse square root and is finite. At the critical impact associated with a retained nondegenerate maximum, the leading radial factor is quadratic in the displacement from the photon sphere, producing logarithmic growth as the critical trajectory is approached. If the maximum lies at $R$ and $V_i'(R)<0$, the radial factor instead has a simple zero at the critical endpoint and the grazing phase stays finite. A maximum at the throat with $V_i'(R)=0$ and $V_i''(R)<0$ still gives a logarithmic limit, now approached from the retained side. The position of the cut therefore determines which critical phases are singular in the deformation intervals of \cref{tab:barriers}.

Suppose the observer-side maximum is at the throat with $V_1'(R)<0$, while the mapped potential on $\mathcal M_2$ has slope $D_2=\partial_r V_2^{(1)}(R)>0$. As $b_1$ approaches the upper return threshold $b_{R,1}$ from below, the gap $\delta=b_1^{-2}-V_1(R)$ tends to zero from above. Expanding the mapped potential in \cref{eq:mapped-potential} gives $r_{t,2}-R\sim\delta/D_2$. In areal radius the leading integrand for the round trip is $2/[ZR^2\sqrt{\delta-D_2(r-R)}]$, so
\begin{equation}
 \Phi_{2,\rm rt}\sim\frac{4\sqrt{\delta}}{ZR^2 D_2}
 \qquad (\delta\to0^+).
 \label{eq:throat-return-phase}
\end{equation}
The far-side phase vanishes as the excursion contracts to the throat. Since $A_1$ has a finite limit, \cref{eq:winding-returned} gives $n_2\to n_1(b_{R,1}^-)$ and $n_3\to 2n_1(b_{R,1}^-)$. Thus a return window can have finite winding at its upper edge when the improvement moves the observer-side photon sphere inside the cut and the far-side barrier is retained.

\subsection{Observer-side transfer functions}\label{subsec:disk-crossing}

For a polar observer and an equatorial plane, the line of intersection of the ray plane with the equator is perpendicular to the observer's radial direction. The successive crossing angles are $\Phi_j=(2j-1)\pi/2$ for integers $j\geq1$~\cite{Zhong2026Asymmetric}. The index counts crossings along the complete ray, including angular targets attained in $\mathcal M_2$. The observer-side transfer radius $r_j(b_1)$ is defined when the target is reached on a leg in $\mathcal M_1$. Inverting the angular advance on that leg gives
\begin{equation}
 \Phi_j=
 \begin{cases}
  \mathcal J_1(0,1/r_j;b_1), & \text{incoming},\\
  \Phi_{\rm sc}-\mathcal J_1(0,1/r_j;b_1),
      & \text{scattered, outgoing},\\
  2\pi n_3-\mathcal J_1(0,1/r_j;b_1),
      & \text{returned, outgoing}.
 \end{cases}
 \label{eq:transfer-inversion}
\end{equation}
On a scattered path the turn at $\Phi_{\rm sc}/2$ separates the first two cases. For a ray that reaches the shell, an incoming crossing on $\mathcal M_1$ occurs if $\Phi_j\leq A_1$. The outgoing leg after return has a finite exterior crossing when
\begin{equation}
 n_2<\frac{2j-1}{4}<n_3 .
 \label{eq:returned-crossing}
\end{equation}
The lower equality gives the throat, and the upper equality gives the limit $r_j\to\infty$. A target at a turning point or at the shell is counted once at the shared endpoint of the adjacent legs. Re-entry before a target and enough remaining winding to reach it are distinct conditions. An interval with total advance below the same target can separate two allowed impact intervals inside a single return window.

For emission confined to areal radii $r_{\rm in}\le r\le r_{\rm out}$ on $\mathcal M_1$, the emitting interval in the retained exterior begins at $r_{\rm min}=\max(R,r_{\rm in})$ and is empty if $r_{\rm min}>r_{\rm out}$. Each target keeps its index $j$ and its associated exterior and radial leg when the emitting support is applied. Targets on $\mathcal M_2$ and those outside the emitting interval make no contribution from $\mathcal M_1$. For the outgoing leg after a return, $\mathcal J_1(0,1/r;b_1)$ decreases with $r$. Hence the radial condition $r_{\rm min}\le r_j\le r_{\rm out}$ on that leg is equivalent to
\begin{equation}
 \begin{aligned}
  \mathcal J_1(0,1/r_{\rm out};b_1)
  &\le 2\pi n_3-\Phi_j\\
  &\le\mathcal J_1(0,1/r_{\rm min};b_1).
 \end{aligned}
 \label{eq:returned-support}
\end{equation}
Varying the emitting radii can remove part or all of a transfer branch within the same return interval. Where the branch is differentiable and $\partial_r\Phi$ is finite and nonzero, implicit differentiation of \cref{eq:transfer-inversion} gives
\begin{equation}
 \frac{dr_j}{db_1}
 =-\left.\frac{\partial_{b_1}\Phi}{\partial_r\Phi}\right|_{r=r_j},
 \label{eq:transfer-slope}
\end{equation}
with $\Phi(r,b_1)$ evaluated on the selected leg. A steep transfer function compresses a radial interval into a narrow range of observer impacts. The emitting support and frequency shift at the intersection then determine how this geometrical mapping enters the intensity.

\subsection{Dependence on the improvement prescription}\label{subsec:transfer-comparison}

At equal masses, setting both $q_i$ to zero in \cref{eq:classical-lapse,eq:impact-matching} recovers the Schwarzschild control. The two thresholds coincide and the return interval collapses. In the improved cases the scale-dependent Newton coupling affects the angular advance through the lapse in \cref{eq:leg-phase}. For the same admissible radial leg and the same local impact, a larger lapse reduces the radicand and increases the angle accumulated on that leg. Critical impacts, turning radii and the impact map also change with the prescription. Each of these dependences enters the comparison of the complete paths.

At fixed $M,R,q$, C--B and C--S have identical $n_1$ and identical transfer radii on the initial and scattered legs because the observer's lapse is C in both. Their returned crossings depend on the far-side advance and on $Z$. In B--S and C--S the intrinsic far-side potential is the Schwarzschild one. Changing the observer's improvement prescription changes both $A_1$ and the far-side local impact through the throat lapse. For C--B the running coupling enters the intrinsic angular integral on each exterior. When the observer-side photon sphere is excised and the far-side barrier is retained, the coefficient in \cref{eq:throat-return-phase} depends on the far-side slope and on the lapse ratio at the shell. The allowed crossing orders and their emitting subset then follow from \cref{eq:returned-crossing,eq:returned-support}.

\begin{figure*}[!t]
 \centering
 \begin{minipage}{\textwidth}
  \centering
  \includegraphics[width=\linewidth]{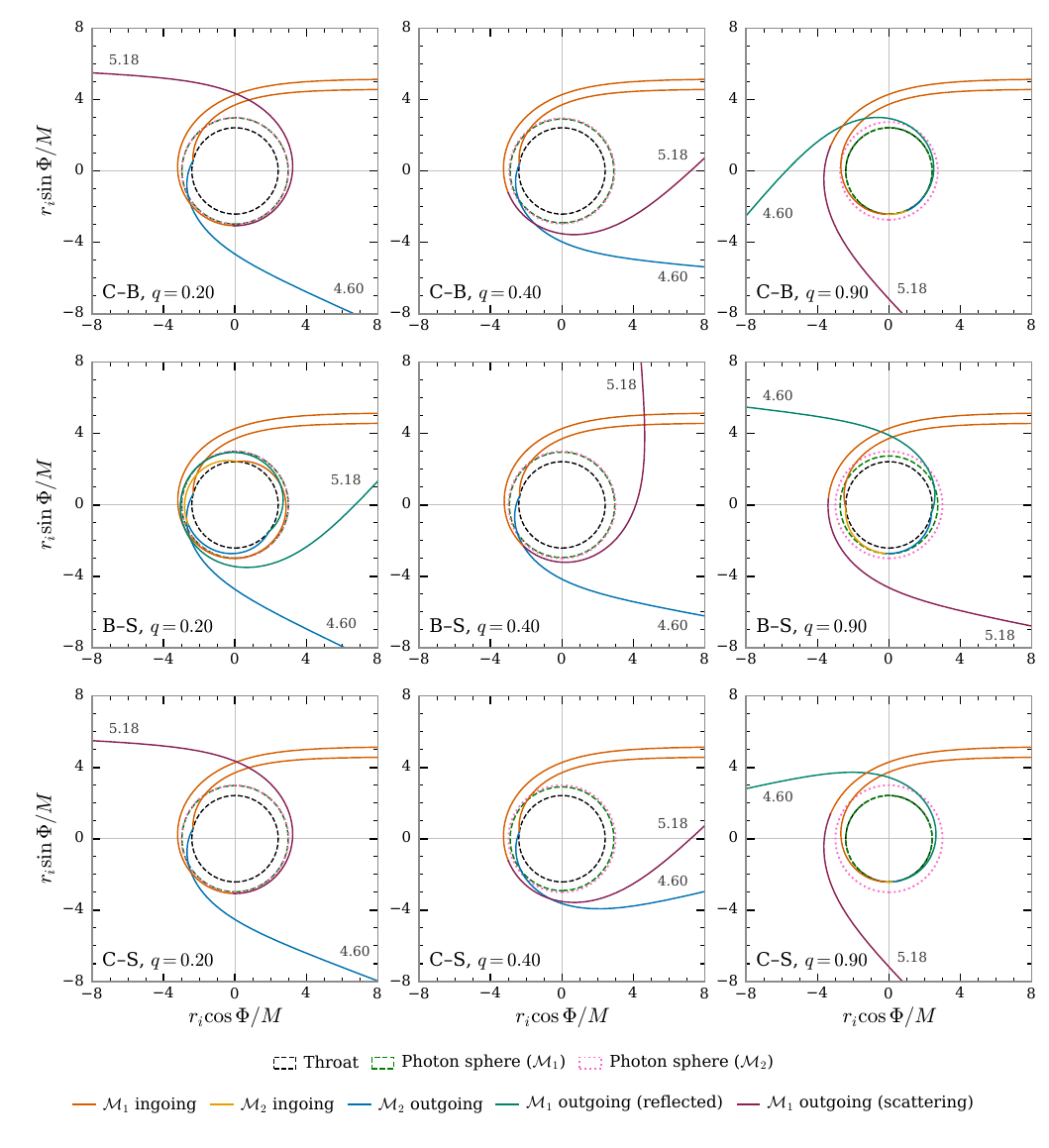}
  \caption{Null trajectories projected onto the ray plane for $M_1=M_2=M$ and $R/M=2.42$, with an asymptotic observer on $\mathcal M_1$. Rows show C--B, B--S, and C--S from top to bottom. Columns use $q=0.20$, $0.40$, and $0.90$ from left to right on each improved side. The planar coordinates $r_i\cos\Phi/M$ and $r_i\sin\Phi/M$ use the areal radius of the exterior containing each segment and the continuous angle of \cref{eq:leg-phase}. The numbers beside the outgoing segments give the incident impact $b_1/M=4.60$ or $5.18$. The concentric markers identify the throat and the two retained photon spheres. Outgoing segments in $\mathcal M_1$ distinguish reflection in $\mathcal M_2$ from scattering in $\mathcal M_1$.}
  \label{fig:ray-trajectories}
 \end{minipage}
\end{figure*}

\Cref{fig:ray-trajectories} samples the three classes separated by \cref{eq:thresholds,eq:return-window}. At $b_1/M=4.60$, the ray is below both thresholds for all three pairs at $q=0.20$ and $0.40$. It crosses the throat and escapes through $\mathcal M_2$. At $q=0.90$, the mapped threshold $b_{*,2}^{(1)}$ has fallen below this impact in each pair, while $b_{*,1}$ remains above it. The ray then turns in $\mathcal M_2$ and emerges again in $\mathcal M_1$.

At $b_1/M=5.18$, return occurs only for B--S at $q=0.20$, for which the reduced return interval is $(5.15448,5.18455)$. At the same $q$, C--B and C--S share the observer-side threshold $b_{*,1}/M\simeq5.17288$ and scatter along the same path in $\mathcal M_1$. At $q=0.40$ and $0.90$, all three observer-side thresholds are below $5.18$, and the entire ray stays in $\mathcal M_1$. In the equal-mass S--S limit the two thresholds coincide at $3\sqrt{3}\,M$, so both selected impacts give transmission.

The running coupling enters the two prescriptions through their lapses and changes the relative positions of the two impact thresholds. For B--S and C--S the intrinsic Schwarzschild barrier on $\mathcal M_2$ is fixed, and its mapped threshold varies through $Z$ in \cref{eq:thresholds}. For C--B both intrinsic potentials vary with $q$. A returning ray acquires the additional phase $\Phi_{2,\rm rt}$ before re-entry. That phase fixes the starting angle of its outgoing leg in $\mathcal M_1$, and \cref{eq:returned-crossing,eq:returned-support} determine whether a given equatorial target lies on that leg within the emitting annulus.

\begin{figure*}[!t]
 \centering
 \begin{minipage}{\textwidth}
  \centering
  \includegraphics[width=\linewidth]{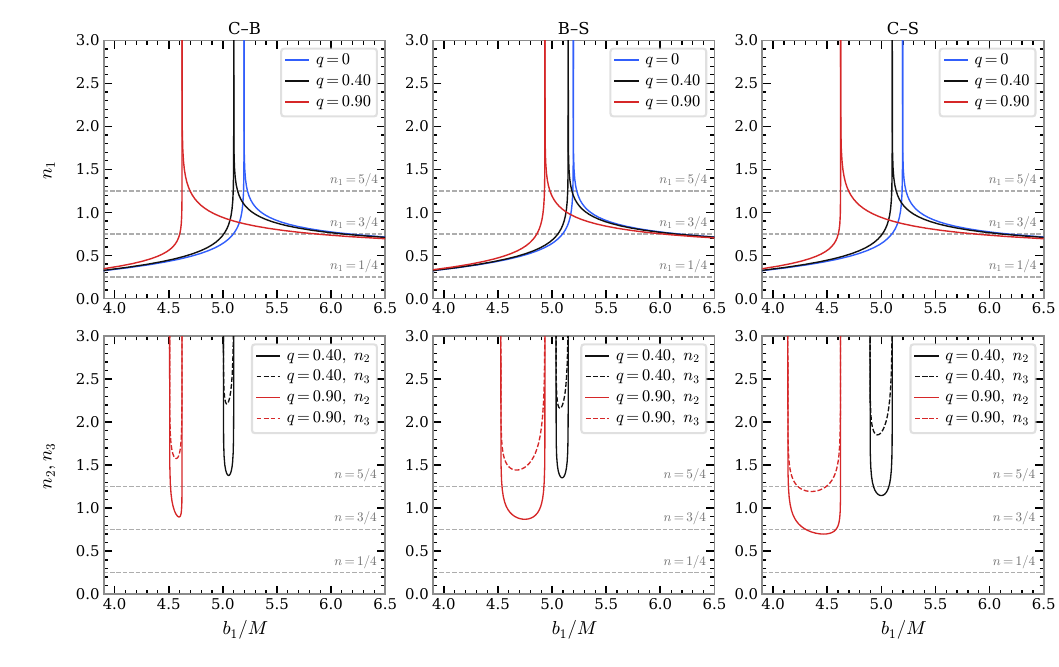}
  \caption{Orbit numbers for C--B, B--S, and C--S from left to right, with $M_1=M_2=M$, $R/M=2.42$, and an asymptotic observer on $\mathcal M_1$. Blue, black, and red curves give $q=0$, $0.40$, and $0.90$, respectively, on the improved sides. The upper row shows $n_1$, the angle in turns up to the first shell encounter or over the full scattered path. The lower row shows $n_2$ at re-entry (solid) and $n_3$ at escape (dashed) for returned rays. The equal-mass S--S control at $q=0$ has coincident barriers and no return branch. The horizontal guides mark the first three equatorial targets. The upper ordinate limit of three turns clips the curves near the critical impacts.}
  \label{fig:orbit-numbers}
 \end{minipage}
\end{figure*}

The three upper panels of \cref{fig:orbit-numbers} share the S--S curve at $q=0$. Its coincident barriers leave no return interval. At fixed positive $q$, C--B and C--S still share the same $n_1$ because their incoming and scattered phases depend on the same C lapse. Scheme C suppresses the Newton coupling more strongly than B at the same $q$, raising the lapse and shifting the critical impact farther below the S--S value $3\sqrt{3}\,M$. At $q=0.90$, the singularity lies at $b_1/M\simeq4.6234$ with C on the observer side and at $4.9340$ with B. Both photon spheres are retained throughout the figure. The growth of the returned phases at the lower edge of each interval comes from the turning point near the far photon sphere. At the upper edge it comes from the approach to the observer-side sphere.

At $q=0.90$ and $b_1/M=4.55$, all three pairs return, with $n_2\simeq0.982$, $1.132$, and $0.722$ for C--B, B--S, and C--S, respectively. The two pairs with C on the observer side share $n_1$ at this impact. Their difference in $n_2$ therefore comes entirely from the round trip in $\mathcal M_2$, through its lapse and the impact map in \cref{eq:leg-phase,eq:impact-matching}. In B--S and C--S, the intrinsic Schwarzschild potential is fixed. The observer-side quantum improvement affects that leg through the conversion of $b_1$ to the local impact $b_2$. The minima of $n_2$ and $n_3$ decrease in all three pairs from $q=0.40$ to $0.90$. At both deformations, C--S has the widest return interval and the lowest minima.

Among the cases shown, only C--S at $q=0.90$ reaches the second equatorial target on the outgoing leg after return. In this case, $n_2$ falls below $3/4$ between $b_1/M\simeq4.3072$ and $4.5785$, while $n_3$ stays above that guide. For the third crossing, the minimum of $n_3$ is about $1.195$, below $5/4$, separating the two allowed intervals by rays that escape before accumulating the required angle. These differences follow from the winding on the effective geometries and the angular condition in \cref{eq:returned-crossing}. The contribution to an image also requires a crossing within the emitting support of \cref{eq:returned-support}.

\begin{figure*}[!t]
 \centering
 \begin{minipage}{\textwidth}
  \centering
  \includegraphics[width=\linewidth]{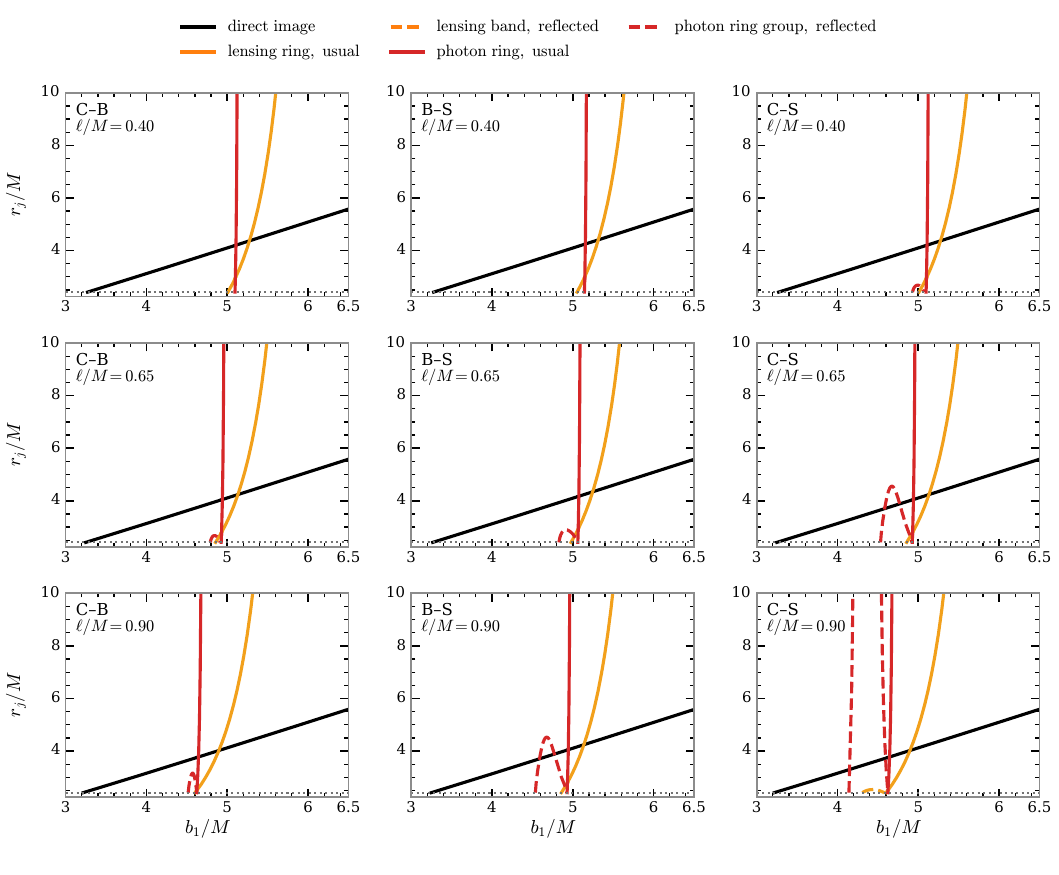}
  \caption{Equatorial transfer radii $r_j/M$ versus observer impact $b_1/M$ for $M_1=M_2=M$ and $R/M=2.42$, with an asymptotic polar observer on $\mathcal M_1$. The columns are C--B, B--S, and C--S. The rows use $\ell/M=0.40$, $0.65$, and $0.90$ on the improved sides. Black, orange, and red solid curves give the usual first, second, and third crossings in $\mathcal M_1$. Dashed orange and red curves give the second and third crossings on the outgoing leg after reflection in $\mathcal M_2$. The dotted line marks the throat. The crossing index counts equatorial targets along the full ray. The ordinate limits set the displayed radial range.}
  \label{fig:equatorial-transfer}
 \end{minipage}
\end{figure*}

The reflected branches of \cref{fig:equatorial-transfer} select individual equatorial crossings after re-entry into $\mathcal M_1$. The returning B--S trajectory with $q=0.20$ and $b_1/M=5.18$ in \cref{fig:ray-trajectories} re-enters at $n_2\simeq1.89$, after the first three targets. At $q=0.90$ and $b_1/M=4.60$, the returning ray in each pair reaches the third target after re-entry. The corresponding radii are $r_3/M\simeq2.94$, $3.90$, and $3.44$ in C--B, B--S, and C--S, respectively. At this impact the two pairs with C on the observer side have identical phases on the initial leg. The smaller round-trip advance in C--S places the third crossing farther from the throat along the outgoing leg than in C--B.

At $q=0.40$, the reflected third crossing is available only in C--S. At $q=0.65$ it occurs in all three pairs, with the widest interval in C--S. At $q=0.90$ the two third-order intervals in C--S correspond to the angular gap found in \cref{fig:orbit-numbers}. The effective running of Newton's coupling changes the lapse that enters \cref{eq:leg-phase} and the matching factor in \cref{eq:impact-matching}. For the pairs with a Schwarzschild second exterior, the change in its phase at fixed observer impact is induced by the conversion to the local impact. In C--B the B lapse also enters the round-trip integral. As $q\to0$, the common equal-mass S--S geometry is recovered. Both impact thresholds coincide in this control, leaving only the usual branches.

The second crossing after return in C--S at $q=0.90$ samples radii from the throat to about $2.54M$. An ISCO-truncated disk in C excludes this branch by \cref{eq:returned-support}. Between the two critical impacts, unequal-mass classical and RG-improved junctions likewise yield one returned second-order and two returned third-order branches~\cite{Peng2021Observational,Chen2024Additional}. Here that pattern is realized by C--S at $q=0.90$, while the other pairings lack the returned second-order branch at the displayed deformations.

\section{Emission prescriptions and optical observables}\label{sec:optical-observables}

\subsection{Disk support and gas kinematics}\label{subsec:emitting-disk}

The transfer radii in \cref{fig:equatorial-transfer} specify where a ray can sample the equatorial plane. To assign an intensity to these intersections, we place an optically and geometrically thin test disk in $\mathcal M_1$ and take $\mathcal M_2$ to be dark. The disk emits isotropically in the gas frame. We neglect absorption and scattering and treat each emitting crossing as a local surface contribution. The emitting medium leaves the metric and the shell matching unaffected.

For circular gas motion let $v^\mu$ be the emitter four-velocity in the coordinates of \cref{eq:metric} on $\mathcal M_1$, and let $\Omega_{\rm e}=d\phi/dt_1$ denote its angular velocity. We choose positive azimuthal rotation. The radial geodesic equation at constant $r$ fixes $\Omega_{\rm e}$ and the timelike normalization fixes $v^t$. The result is
\begin{equation}
 \Omega_{\rm e}^2=\frac{f_1'}{2r},\qquad
 v_{\rm circ}^{\mu}
 =\frac{(1,0,0,\Omega_{\rm e})}{\sqrt{f_1-rf_1'/2}} .
 \label{eq:disk-circular-motion}
\end{equation}
Here $r$ is the areal radius on $\mathcal M_1$, and $\Omega_{\rm e}$ has inverse-length units. Circular motion requires $f_1>0$, $f_1'>0$, and $2f_1-rf_1'>0$. We use the stable branch connected to large radius. Let $r_{\rm I}$ be the radius of the ISCO on this branch in the seed. The effective radial potential for a timelike particle of fixed specific angular momentum $\mathcal L$ is $f_1(1+\mathcal L^2/r^2)$. Setting its first and second radial derivatives to zero at fixed $\mathcal L$ gives
\begin{equation}
 \left[r f_1 f_1''+3f_1f_1'-2r(f_1')^2\right]_{r=r_{\rm I}}=0 .
 \label{eq:disk-isco}
\end{equation}
The physical root lies on the circular family satisfying the above conditions and is approached from the side with stable radial perturbations. In the Schwarzschild limit it reduces to $r_{\rm I}=6M$.

When the emitting support extends inward of $r_{\rm I}$, we use an inward geodesic with the energy and angular momentum per unit rest mass inherited from the circular solution at $r_{\rm I}$. These are $\mathcal E_{\rm I}=f_1(r_{\rm I})v_{\rm circ}^{t}(r_{\rm I})$ and $\mathcal L_{\rm I}=r_{\rm I}^2v_{\rm circ}^{\phi}(r_{\rm I})$, with dimensions one and length, respectively. The normalization and these conserved quantities give the inward branch
\begin{equation}
 v_{\rm in}^{\mu}
 =\left(\frac{\mathcal E_{\rm I}}{f_1},
   -\sqrt{\mathcal E_{\rm I}^2-f_1(1+\mathcal L_{\rm I}^2/r^2)},
   0,\frac{\mathcal L_{\rm I}}{r^2}\right).
 \label{eq:disk-inward-motion}
\end{equation}
This branch applies in the connected real interval below $r_{\rm I}$ on the retained emitting exterior. It joins the circular velocity at $r_{\rm I}$ with zero radial component. The inward separatrix specifies a pressure-free velocity field, with the marginal orbit providing its limiting constants.

We compare three phenomenological profiles of emitted bolometric intensity, indexed by $a=1,2,3$, with common normalization $I_0>0$ and radial scale $M$. The inner edges lie at the ISCO, the photon sphere, and the seed horizon, respectively. The last two laws allow emission from plunging gas in the retained exterior. We adopt the radial laws used in Ref.~\cite{Zhong2026Asymmetric}, with all their characteristic radii evaluated in the observer-side seed:
\begin{equation}
\begin{aligned}
 \frac{I_{\rm em}^{(1)}(r)}{I_0}
   &= [1+(r-r_{\rm I})/M]^{-2}, &&r>r_{\rm I},\\
 \frac{I_{\rm em}^{(2)}(r)}{I_0}
   &= [1+(r-r_{{\rm ph},1})/M]^{-3}, &&r>r_{{\rm ph},1},\\
 \frac{I_{\rm em}^{(3)}(r)}{I_0}
   &= \frac{H(r)}{H(r_{+,1})}, &&r>r_{+,1}.
\end{aligned}
 \label{eq:disk-emission-laws}
\end{equation}
Here $H(r)=\pi/2-\arctan[1+(r-r_{\rm I})/M]$. Each law vanishes at and below its stated inner edge. The actual support is further restricted to $r\geq R$ and to the adopted outer edge $r_{\rm out}$. In particular, the third profile is normalized by the seed horizon while its innermost retained emission comes from the vicinity of $R$. For an isolated seed used as a control, the geometric restriction is instead the exterior of the seed horizon. All the weights in \cref{eq:disk-emission-laws} are set by $\mathcal M_1$. Changing the opposite exterior at fixed $\mathcal M_1$ therefore holds the disk law and gas motion fixed.

\begin{figure*}[!t]
 \centering
 \begin{minipage}{\textwidth}
  \centering
  \includegraphics[width=\linewidth]{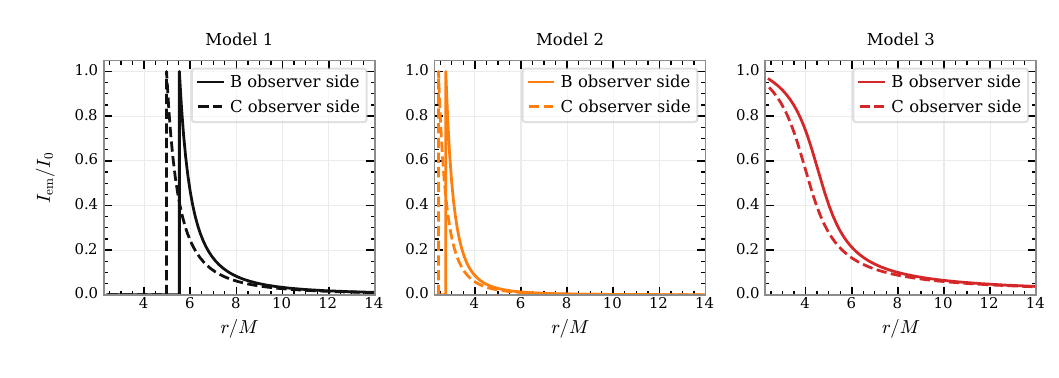}
  \caption{Local bolometric intensity $I_{\rm em}/I_0$ for emission profiles 1, 2, and 3 from left to right. Solid and dashed curves use scheme B and scheme C on the observer side, respectively. Both use $q=0.90$, $M_1=M_2=M$, and $R/M=2.42$. The profiles are evaluated on the retained disk radii $r\geq R$. Profile 1 starts at the innermost stable circular orbit, profile 2 at the seed photon sphere, and profile 3 extends to the throat with its normalization set by the seed horizon.}
  \label{fig:local-emission-profiles}
 \end{minipage}
\end{figure*}

At fixed mass and deformation, the stronger suppression of the Newton coupling in C changes the characteristic radii of the disk through the observer-side lapse. In \cref{fig:local-emission-profiles}, the inner edge of profile 1 shifts from $5.53M$ in B to $4.97M$ in C. The onset of profile 2 shifts from $2.74M$ to $2.4233M$, just outside the throat for C. Thus C provides emitting radii closer to the throat in both profiles. Above both onsets in a given panel, the smaller onset of C increases the radial argument in the corresponding power law of \cref{eq:disk-emission-laws}, giving a lower local intensity at the same radius.

For profile 3 the same retained inner radius $R$ applies in both exteriors. Both the ISCO in the shape function and the seed horizon in its normalization depend on the observer's prescription, giving $I_{\rm em}/I_0\simeq0.965$ for B and $0.929$ for C at the throat. In the classical limit $q=0$, the radii entering each law coincide and both curves reduce to the same Schwarzschild profile. For the positive deformation shown, the C curve serves as the local source for both C--B and C--S. The differences between their returned crossings therefore arise from the matched photon paths and the associated frequency weights. In particular, profile 2 can illuminate the part of the second returned branch of C--S in \cref{fig:equatorial-transfer} above its photon-sphere onset, while profile 3 can also illuminate the part between that onset and the throat.

\subsection{Inclined ray tracing and frequency transfer}\label{subsec:imaging-method}

We use a static observer at infinity in $\mathcal M_1$. Since $f_1$ tends to unity, the physical screen radius is $b_1$. Let $\iota$ be the inclination to the disk normal, with $0\le\iota<\pi/2$, and let $\chi\in[0,2\pi)$ be the screen azimuth. The screen coordinates are $(X_{\rm scr},Y_{\rm scr})=b_1(\cos\chi,\sin\chi)$, with $X_{\rm scr}$ along the disk line of nodes as projected on the screen. To fix signs, take the observer direction to be $(\sin\iota,0,\cos\iota)$ in an auxiliary Euclidean representation of the spherical angles. The transverse direction of the backward ray at infinity is $(-\cos\iota\sin\chi,\cos\chi,\sin\iota\sin\chi)$. The radial unit vector on the ray plane has a component along the disk normal equal to $\cos\iota\cos\Phi+\sin\iota\sin\chi\sin\Phi$. Its zeros give the inclined generalization of the targets of \cref{subsec:disk-crossing},
\begin{equation}
 \Phi_j(\iota,\chi)=
 \left(j-\tfrac12\right)\pi+\arctan(\tan\iota\sin\chi).
 \label{eq:inclined-disk-target}
\end{equation}
We take the principal branch of the arctangent. Inclination changes the phase at which a ray meets the disk plane, while the radial path and matched impact remain those of the spherical geometry at that $b_1$. We use \cref{eq:transfer-inversion} at these new targets. The crossing index runs along the full path. In particular, a target lying in $\mathcal M_2$ uses its usual index and gives zero emitted intensity.

Let $k_\mu$ be the covariant four-momentum of the future-directed photon and $s_j$ the sign of its radial component at crossing $j$. This sign is positive on a backward-traced inward leg and negative on a backward-traced outward leg. The radial null equation and the projection of the ray's angular momentum onto the disk normal give
\begin{equation}
 \frac{k_r}{E_1}=\frac{s_j}{f_1}\sqrt{1-b_1^2V_1},
 \qquad
 \frac{k_\phi}{E_1}=-b_1\sin\iota\cos\chi .
 \label{eq:imaging-photon-momentum}
\end{equation}
The quantities in the first relation are evaluated on the accepted segment in $\mathcal M_1$. At a turning point the radial term vanishes. The observer measures frequency proportional to $E_1$, while the gas measures frequency proportional to $-k_\mu v^\mu$. The ratio $\varrho_j$ of observed to emitted frequency is thus
\begin{equation}
 \varrho_j=\left.
 \left(v^t-v^r\frac{k_r}{E_1}
           -v^\phi\frac{k_\phi}{E_1}\right)^{-1}\right|_{r_j}.
 \label{eq:disk-frequency-ratio}
\end{equation}
Both terms that involve spatial momentum arise from relative motion at the emitting point. In the polar limit, \cref{eq:inclined-disk-target} returns the equatorial targets of \cref{subsec:disk-crossing} and $k_\phi$ vanishes. A circular emitter has $\varrho_j=\sqrt{f_1-r_j f_1'/2}$ in this limit. A plunging emitter retains the radial Doppler term even for a polar view. At the same radius and impact, an inward-moving photon then has a larger frequency ratio than an outward-moving photon.

Let $\mathcal S_a(b_1,\chi;\iota)$ denote the set of indices of accepted crossings in the support of profile $a$. For the three-order prescription, $j\leq3$ and each term must satisfy both the side and radial support conditions. Along each vacuum ray the ratio of specific intensity to the cube of frequency is invariant. The frequency interval transforms by an additional factor $\varrho_j$ when integrating over frequency. The observed bolometric intensity for the surface prescription is
\begin{equation}
 \mathscr I_a(b_1,\chi;\iota)
   =\sum_{j\in\mathcal S_a(b_1,\chi;\iota)}
       \varrho_j^4 I_{\rm em}^{(a)}(r_j).
 \label{eq:observed-bolometric-image}
\end{equation}
In a polar view this intensity depends only on $b_1$. Integrating over azimuth or screen radius gives complementary radial and azimuthal profiles, respectively,
\begin{equation}
\begin{aligned}
 \mathcal P_{a,\chi}(b_1;\iota)
   &=\int_0^{2\pi}\mathscr I_a(b_1,\chi;\iota)\,d\chi,\\
 \mathcal P_{a,b}(\chi;\iota)
   &=\int_0^{b_{\max}}\mathscr I_a(b_1,\chi;\iota)\,d(b_1/M).
\end{aligned}
 \label{eq:inclined-image-profiles}
\end{equation}
Here $b_{\max}$ is a common radial limit for comparisons. Both profiles have the units of intensity. Integration over the physical screen area uses the measure $b_1\,db_1\,d\chi$. Brightness comparisons use the same $I_0$ and a common intensity scale at fixed emission prescription.

\subsection{Analytic image contrasts}\label{subsec:analytic-image-contrasts}

The image separates into emission from the usual crossings in $\mathcal M_1$ and emission from crossings on its outgoing leg after return from $\mathcal M_2$. Let $\mathscr I_{a,{\rm ret}}$ denote the second contribution to \cref{eq:observed-bolometric-image}. At common $q$, $M$, and $R$, C--B and C--S have the same observer-side transfer radii and radial signs on their usual branches, the same source support, and the same gas velocity. Consequently, for any fixed view and profile,
\begin{equation}
 \mathscr I_a^{\mathrm{C--B}}-\mathscr I_a^{\mathrm{C--S}}
 =\mathscr I_{a,{\rm ret}}^{\mathrm{C--B}}
  -\mathscr I_{a,{\rm ret}}^{\mathrm{C--S}} .
 \label{eq:image-contrast-common-observer}
\end{equation}
The common arguments are those of \cref{eq:observed-bolometric-image}. This difference can be supported only inside the union of their return intervals and only at impacts with luminous crossings. For B--S and C--S, the common Schwarzschild exterior on the far side leaves its intrinsic radial potential fixed. The two observer-side lapses change the impact map, the observer-side phase and the gas motion. They also shift the characteristic radii used to assign emission. A comparison at a fixed areal support can isolate the effects of propagation and frequency transfer from the displacement of the emitting edge.

The second crossing after return in C--S in \cref{fig:equatorial-transfer} illustrates the effect of the disk onset. In the polar view, its radius at $q=0.90$ lies inside the stable circular region's inner edge. Profile $1$ suppresses this contribution. Profile $2$ admits the part of the branch above $r_{{\rm ph},1}$, and profile $3$ admits intersections down to the throat, subject to the outer edge of the disk. The same geometric branch therefore samples different emitting domains even before the radial Doppler weight is applied. At equal masses and $q=0$, the S--S return interval closes. For an isolated seed control with the same observer-side metric and the same radial support above $R$, coincident observer-side segments carry the same intensity weights. Extending the control disk inside $R$ adds emission from radii removed by the junction.

Inclination affects both the crossing geometry and the frequency weight. The angular displacement in \cref{eq:inclined-disk-target} changes the intersections selected by the disk, including the order and radial extent of luminous crossings after return. The critical impacts in \cref{eq:thresholds} are independent of $\iota$ and $\chi$ because the radial equation depends on $b_1$. For the azimuths $\chi$ and $\pi-\chi$ at fixed $b_1$ and $\iota$, the disk targets and radial momentum coincide. The azimuthal momentum in \cref{eq:imaging-photon-momentum} reverses sign, so the brightness difference between those screen points follows from the azimuthal Doppler term. The inclination therefore changes which branches emit and how they are weighted, while their critical impacts are fixed by the geometry.

\subsubsection{Face-on}\label{subsec:face-on-model-one}

\begin{figure*}[!t]
 \centering
 \begin{minipage}{\textwidth}
  \centering
  \includegraphics[width=\linewidth]{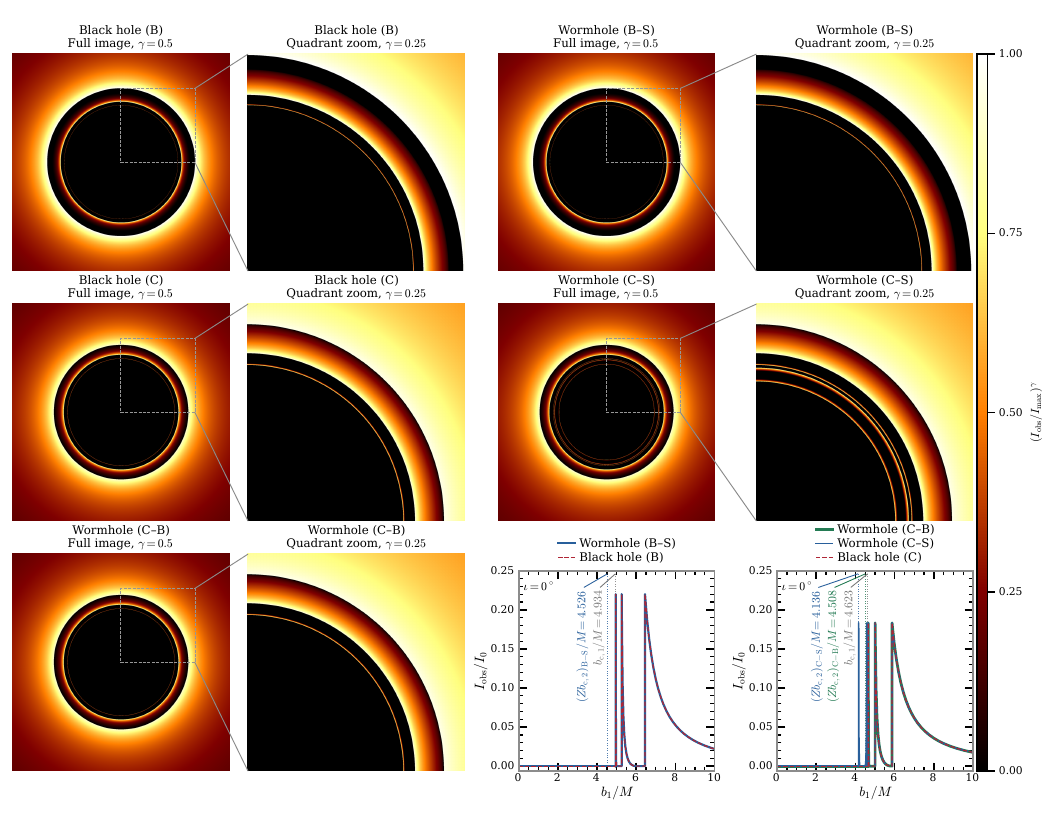}
  \caption{Face-on bolometric images and radial intensity profiles for emission model 1 at $q=0.90$ on the improved sides, with $M_1=M_2=M$ and $R/M=2.42$. The emitting disk occupies $r_{\rm I}<r\leq 10^3M$ in $\mathcal M_1$, and each profile sums the first three equatorial targets. Each full screen extends from $-9.5M$ to $9.5M$ along both axes. Gray connectors identify the first-quadrant zoom of side $6.5M$. The maps use $(I_{\rm obs}/I_{\max})^\gamma$ with $I_{\max}/I_0=0.2202$ shared across the maps, and $\gamma=0.50$ for the full views and $0.25$ for the zooms. The lower panels show the physical intensity $I_{\rm obs}/I_0$. The vertical guides indicate the observer-side critical impact $b_{{\rm c},1}$ in gray and the mapped far-side critical impact $Zb_{{\rm c},2}$ in the color of the corresponding wormhole curve. Vertical segments on the intensity curves join the one-sided values at the emitting edges.}
  \label{fig:face-on-model-one}
 \end{minipage}
\end{figure*}

In \cref{fig:face-on-model-one}, B--S coincides with the B seed, and C--B with the C seed at the sampled face-on resolution. The ordinary crossings share the observer-side lapse, emitting radii and frequency weights within each matched group. In both groups the disk starts outside $R$, so cutting the seed at the throat preserves the emitting portion of the ordinary paths. Both wormholes admit returning rays in \cref{fig:equatorial-transfer}, but the first three equatorial targets either miss the outgoing segment in $\mathcal M_1$ or meet it below the ISCO. C--S shares the ordinary C branches and adds two inner rings from the third crossing on the outgoing leg after return. The comparison at fixed exterior C isolates the far-side contribution in \cref{eq:image-contrast-common-observer}. Replacing the improved B exterior by S changes its potential and the matching factor $Z$. The changed angular advance lets the third crossing move into the emitting disk on two disjoint intervals, as in the ISCO-truncated example of Chen \textit{et al.}~\cite{Chen2024Additional}, with their different lapse, exponential source and static emitters.

The marked impacts delimit propagation. For B--S the return window lies between $b_1/M=4.526$ and $4.934$. For C--B and C--S the observer-side limit is $4.623$ in both cases, and the lower limits are $4.508$ and $4.136$, respectively. The two bright returned intervals of C--S lie at $4.1665\lesssim b_1/M\lesssim4.2308$ and $4.4889\lesssim b_1/M\lesssim4.5776$. Their maxima occur at opposite ends, near $4.1665$ and $4.5776$, where the third crossing approaches the ISCO from the emitting side. The decline toward the other end of each interval corresponds to increasing emission radius and the decreasing source in \cref{eq:disk-emission-laws}. Their luminous boundaries therefore depend on the transfer radii and disk support, as do offsets between brightness peaks and critical curves in thin-disk black-hole images~\cite{Gralla2019Black}. The second returned branch of C--S seen in \cref{fig:equatorial-transfer} lies below the ISCO and remains dark in this model.

Here $I_{\rm obs}=\mathscr I_1(b_1,\chi;0)$ is independent of $\chi$. The first three ordinary onsets, listed from third order to first, occur at $b_1/M\simeq(4.952,5.258,6.447)$ with a B observer and $(4.655,5.007,5.872)$ with a C observer. Each is displaced from the local critical impact. The finite jump in the first emissivity law, weighted by the frequency ratio of the circular gas in \cref{eq:disk-frequency-ratio,eq:observed-bolometric-image}, contributes about $0.2202I_0$ for B and $0.1834I_0$ for C. The two returned C--S peaks approach the latter value for the same reason. With an observer in C, the second-order contribution vanishes near $b_1/M=5.855$, leaving a narrow dark interval before the direct branch starts at $5.872$. The improved lapse thus affects the ordinary peaks through both the transfer radii and the emitter time dilation. At a fixed Schwarzschild far side, as in B--S and C--S, the change in visibility also depends on the observer-side ISCO and the matching of impact parameters.

At $b_1/M=4.60$, the three returned third-order intersections in \cref{fig:equatorial-transfer} fall below their respective ISCOs in \cref{fig:local-emission-profiles}, so the reflected trajectories in \cref{fig:ray-trajectories} are dark at that impact. At $b_1/M=4.55$, the lower angular advance of C--S in \cref{fig:orbit-numbers} places its third returned crossing at about $8.54M$, where the C disk contributes $I_{\rm obs}/I_0\simeq0.0206$. The $q=0$ Schwarzschild limit closes the geometric return window for equal masses. For reflection-symmetric B or C with a throat below the photon sphere and a one-sided ISCO disk, Ref.~\cite{ReboucasOtoniel2026Chaplygin} finds seed-image equality at every inclination. Here a finite return interval can be dark in the polar view and luminous once inclination changes the sampled crossings.

Zhong \textit{et al.}~\cite{Zhong2026Asymmetric} likewise found that a face-on disk truncated at the ISCO can suppress returned light even when the geometric return window stays open. In their string-cloud examples, two returned intensity features were visible in configurations with a nonregular far side, while the configuration regularized on both sides was nearly degenerate with its seed. Here the C--B to C--S comparison holds the observer-side geometry fixed and exposes the corresponding sensitivity to the far-side improvement. The ordering of the local critical radii on the screen, $b_{{\rm c},1}^{\rm C}<b_{{\rm c},1}^{\rm B}<3\sqrt{3}M$, agrees with the seed-shadow calculation of Muniz \textit{et al.}~\cite{Muniz2026}. The brightness peaks quantify the disk's illumination of these geometries under the ISCO prescription. Their offsets from the critical radii depend on the source and transfer functions, and the intensity maps in Ref.~\cite{Muniz2026} use a smooth emissivity concentrated near the photon sphere.

\begin{figure*}[!t]
 \centering
 \begin{minipage}{\textwidth}
  \centering
  \includegraphics[width=\linewidth]{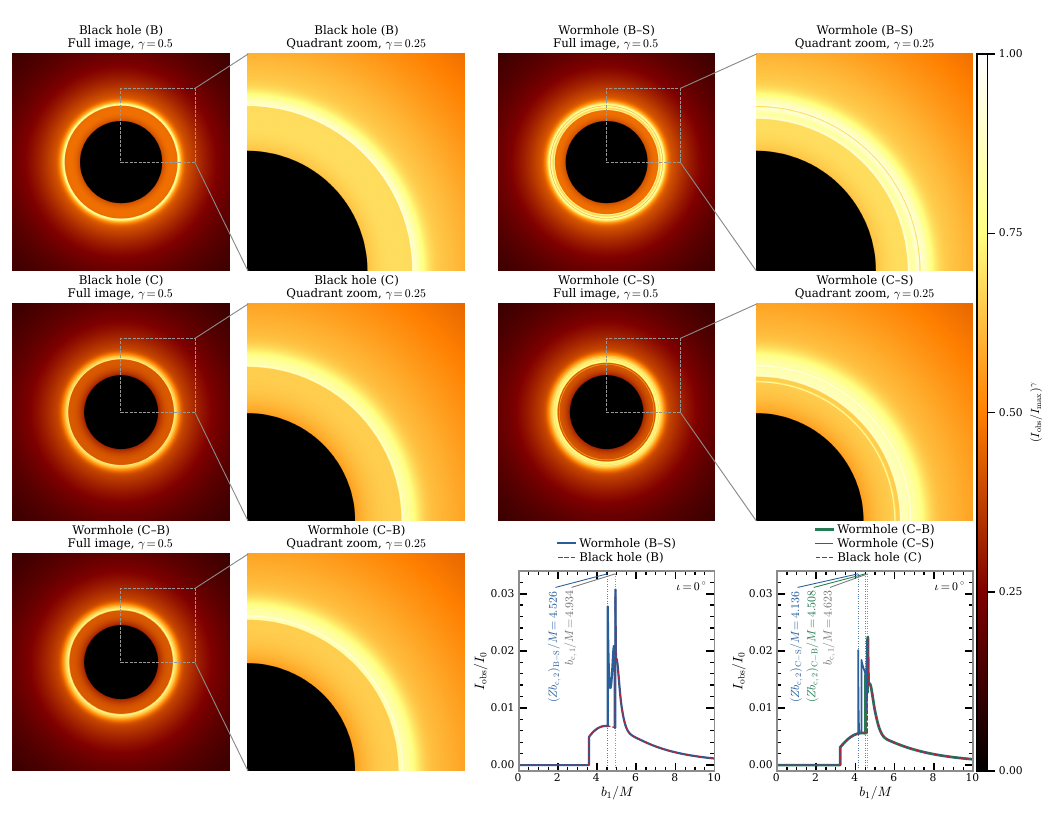}
  \caption{Face-on bolometric images and radial intensity profiles for emission model 2. The geometries, camera, panel arrangement, and first three equatorial targets are as in \cref{fig:face-on-model-one}. The disk occupies $r_{{\rm ph},1}<r\leq 10^3M$ on the observer side. The five maps share $I_{\max}/I_0=0.03071$ and use the same display exponents as \cref{fig:face-on-model-one}. The lower panels show $I_{\rm obs}/I_0$ over $0\leq b_1/M\leq10$ on a common scale. The dotted guides mark the same local and mapped critical impacts as in \cref{fig:face-on-model-one}.}
  \label{fig:face-on-model-two}
 \end{minipage}
\end{figure*}

Moving the inner edge from the ISCO to the observer-side photon sphere admits emission from the plunging gas. The paths and their critical impacts remain those of \cref{fig:matched-potentials,fig:orbit-numbers}. At $b_1/M=4.60$, the third crossing after return in \cref{fig:equatorial-transfer} falls between the photon sphere and the ISCO in all three pairs. The first incoming crossing also lies in this radial range. Both crossings therefore contribute to \cref{fig:face-on-model-two}, with different radial signs in \cref{eq:imaging-photon-momentum,eq:disk-frequency-ratio}. The intensities at this impact are $0.01515I_0$, $0.01677I_0$, and $0.01390I_0$ for C--B, B--S, and C--S, respectively. The corresponding seed intensities are $0.00558I_0$, $0.00682I_0$, and $0.00558I_0$.

The largest peaks in \cref{fig:face-on-model-two} occur at $b_1/M\simeq4.93758$ and $4.63358$ for B and C observers, respectively. These impacts exceed the gray guides at $4.93403$ and $4.62341$. The rays turn outside the observer-side photon sphere and encounter the same emitting material as in the corresponding seed. Both their transfer radii and their frequency weights are equal within each group. The summed heights are $0.03071I_0$ for the B group and $0.02244I_0$ for the C group. Each includes all three orders, with the third contributing the largest term. The locations of the maxima depend on the radial emissivity and the weights in \cref{eq:observed-bolometric-image}. The stronger effective correction in C shifts the observer-side optical scales inward and also changes the radial emission edge and the plunge weights. These dependencies enter together in the difference between the B and C peaks.

The marked far-side impacts delimit the return window in \cref{eq:return-window}. In B--S, the brightest feature with a luminous crossing after return lies at $b_1/M\simeq4.54548$, just above the mapped guide at $4.52621$. The third crossing is at the emitting edge $r_{{\rm ph},1}$ in the one-sided limit and lifts the intensity to $0.02778I_0$. The shoulder immediately below the local guide has an intensity approaching $0.02927I_0$. All three contributions to that shoulder are incident crossings in $\mathcal M_1$ and coincide with the B seed. With a C observer, the maxima that include returned light occur at $b_1/M\simeq4.60816$ for C--B and $4.61234$ for C--S, at $0.02186I_0$ and $0.02199I_0$. Their third-order returned terms have nearly equal weights, although the far-side changes in $Z$ and the angular advance give distinct impact intervals.

The photon-sphere onset also restores returned features in the string-cloud configurations studied by Zhong \textit{et al.}~\cite{Zhong2026Asymmetric}, including a feature for the pair regularized on both sides. Their two configurations with a nonregular far side attain their largest Model B intensities in the returned sector. For the present equal-mass geometries the returned features are fainter than the common scattered peak of each observer-side group. Chen \textit{et al.}~\cite{Chen2024Additional} trace a broad Model 2 excess to their second returned transfer function. The corresponding branch here can contribute only in C--S at the displayed deformations. It supplies light over its supported impact band, with a different radial source and with the frequency transfer of plunging gas.

\begin{figure*}[!t]
 \centering
 \begin{minipage}{\textwidth}
  \centering
  \includegraphics[width=\linewidth]{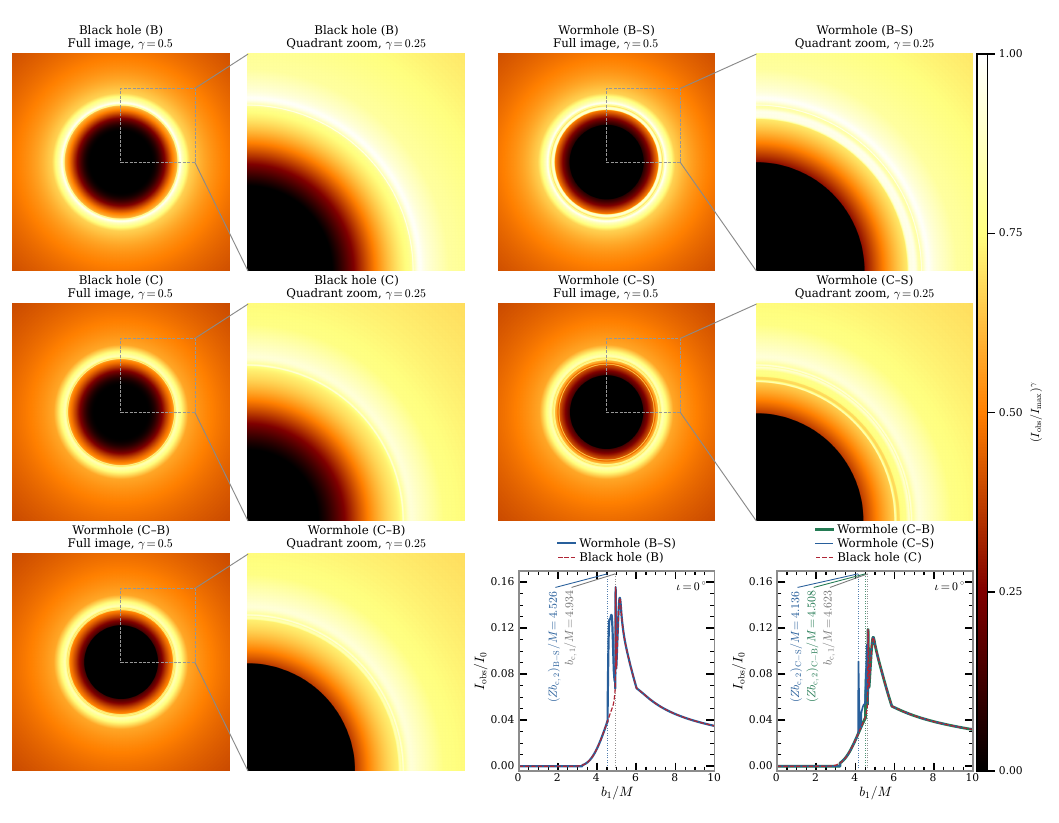}
  \caption{Face-on bolometric images and radial intensity profiles for emission model 3, with the geometry and panel conventions of \cref{fig:face-on-model-one}. The disk extends from the throat to $10^3M$ in each wormhole and from just outside the seed horizon to $10^3M$ in each black-hole control. All maps share $I_{\max}/I_0=0.15577$, with the full-screen and quadrant exponents of \cref{fig:face-on-model-one}. The lower panels show the physical intensity over $0\leq b_1/M\leq10$. The dotted guides retain the geometric critical impacts of \cref{fig:face-on-model-two}.}
  \label{fig:face-on-model-three}
 \end{minipage}
\end{figure*}

The inner disk of model 3 reaches the throat in the wormholes and extends below $R$ in the two seed controls. The first incident crossing at $r_1=R$ gives luminous onsets at $b_1/M\simeq3.24958$ for B--S and $3.21737$ for both C pairs. The corresponding one-sided intensities are $9.54\times10^{-4}I_0$ and $2.85\times10^{-3}I_0$. These features occur below the return windows. At $b_1/M=3$, the wormhole rays exit the emitting exterior before reaching the first equatorial target. The captured seed rays reach that target at $r_1\simeq2.186M$ and $2.220M$ for B and C, respectively, where the control disks still emit. A wormhole--control contrast in \cref{fig:face-on-model-three} can thus contain both returned light and the loss of seed emission from $r<R$.

The marked impacts are unchanged across the three emission laws. For model 3 the largest intensities remain above the gray guides, at $b_1/M\simeq4.94708$ for the B group and $4.64782$ for the C group. The exterior paths give common peak heights of $0.15577I_0$ and $0.11896I_0$ within these groups. The shift from the model 2 maxima follows from the different weighting of the same crossings. Inside the mapped return windows, the largest intensities with light from a returned crossing occur at $b_1/M\simeq4.57230$, $4.73159$, and $4.59014$ for C--B, B--S, and C--S. They are $0.08377I_0$, $0.13161I_0$, and $0.10573I_0$, respectively. The third returned crossing supplies the largest excess over each seed at these impacts. The larger returned peak of C--S relative to C--B follows from the change in transfer when S replaces B on the far side, with the C source and motion held fixed. Holding S fixed and changing the observer exterior from C to B increases the third-order term at the respective returned maximum from $0.06110I_0$ to $0.08283I_0$. The observer-side correction changes the matching, the emission radius and the weight of the plunging gas.

The extra second-order light in C--S provides a direct test of support in \cref{fig:equatorial-transfer}. At $b_1/M=4.308$, the second crossing after return lies at a radius of $2.42166M$, between the throat and the C photon sphere. It first contributes in model 3, with intensity $0.01185I_0$. At $b_1/M=4.55$, the same branch lies at $2.46132M$ and is admitted by both models 2 and 3. The C--S total at that impact is $0.02057I_0$, $0.01648I_0$, and $0.08684I_0$ in models 1, 2, and 3, respectively. Model 2 lights more crossings than model 1 there. Its emissivity gives less weight to the third crossing at $8.54M$, and the total decreases. Extending the inner support and changing the radial law therefore have distinct effects on the summed intensity.

Across \cref{fig:face-on-model-one,fig:face-on-model-two,fig:face-on-model-three}, the largest intensity in the B group decreases from $0.2202I_0$ to $0.03071I_0$ between models 1 and 2, then rises to $0.15577I_0$ in model 3. The C group follows the same ordering, with $0.1834I_0$, $0.02244I_0$, and $0.11896I_0$. The radial profiles show these differences directly on the $I_{\rm obs}/I_0$ scale. The maps have a separate display maximum for each model. The lower maximum in model 2 reflects the concentration of the source near the photon sphere and the frequency weights of those crossings. The large-radius falloff of the arctangent law in \cref{eq:disk-emission-laws} gives model 3 a brighter extended component than model 2 under the same frequency transfer. The height of a narrow peak measures surface brightness, with the area measure in \cref{subsec:imaging-method} governing its contribution to flux.

Zhong \textit{et al.}~\cite{Zhong2026Asymmetric} also obtain a common exterior peak within each matched observer group for their horizon-normalized source. Their string-cloud wormholes retain distinct inner features and show the loss of seed emission inside the cut. These similarities follow from holding the observer-side transfer and source fixed on exterior scattering paths. Their peak heights and ordering among returned features depend on the cloud and regularization parameters. Together with the critical-impact ordering of the improved seeds found by Muniz \textit{et al.}~\cite{Muniz2026}, the comparison distinguishes shifts of the optical barriers, set by the effective metrics, from shifts of the luminous peaks, which also depend on illumination and emitter motion.

\subsubsection{Inclined}\label{subsec:inclined-model-one}

Keeping the geometry and disk of \cref{fig:face-on-model-one}, we vary the inclination for the two wormholes with a C observer exterior and for the matched C seed. This comparison holds the local quantum-improved lapse and the circular emitter motion fixed. Replacing B by S on the far side changes the barrier and the angular advance of returning rays.

\begin{figure*}[!t]
 \centering
 \begin{minipage}{\textwidth}
  \centering
  \includegraphics[width=\linewidth]{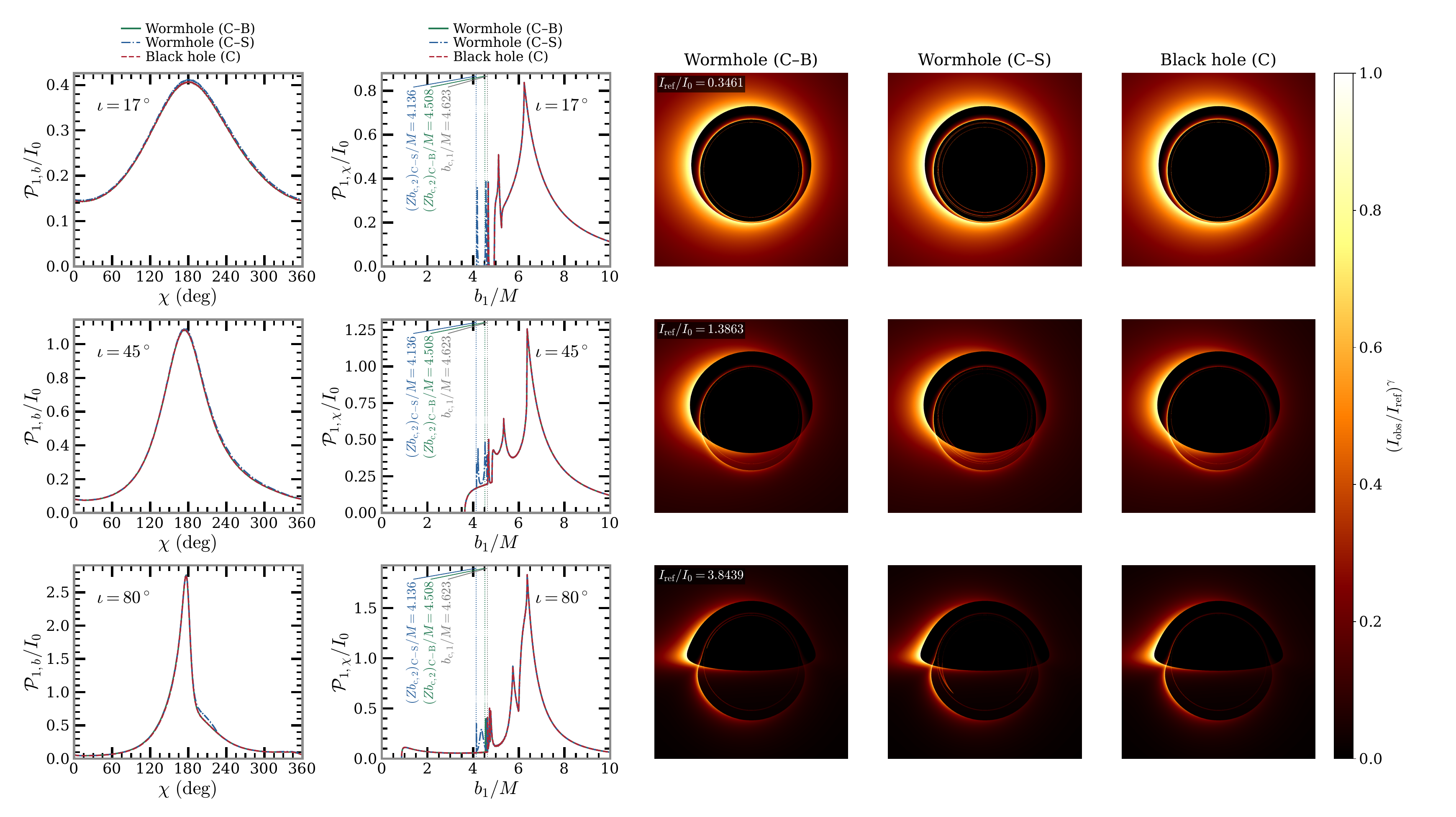}
  \caption{Inclined bolometric images and integrated intensity profiles for emission model 1, with the masses, deformation, throat, and emitting disk of \cref{fig:face-on-model-one}. The rows correspond to $\iota=17^\circ$, $45^\circ$, and $80^\circ$. The first two columns compare C--B, C--S, and the C black hole through $\mathcal P_{1,b}/I_0$ and $\mathcal P_{1,\chi}/I_0$ of \cref{eq:inclined-image-profiles}, with $b_{\max}=10M$. The colored guides mark the mapped far-side critical impacts, and the gray guide marks the common observer-side critical impact. The three map columns show C--B, C--S, and the C black hole, respectively, on square screens of side $19M$. The display transforms the inclined intensity $I_{\rm obs}=\mathscr I_1$ as $(I_{\rm obs}/I_{\rm ref})^\gamma$ with $\gamma=0.50$. The reference $I_{\rm ref}$ is the largest sampled pixel intensity across the three maps in each row and is given in its first map.}
  \label{fig:inclined-model-one}
 \end{minipage}
\end{figure*}

The dominant radial peak in \cref{fig:inclined-model-one} is common to all three geometries. Its sampled position is $b_1/M\simeq6.24$ at $17^\circ$ and $6.37$ at $45^\circ$ and $80^\circ$. These impacts place the turning point outside the C photon sphere, so the same disk crossings and frequency ratios enter the three profiles. The local critical guide at $b_{{\rm c},1}/M=4.623$ marks the transition out of the scattering sector as the impact decreases. The separation between this guide and the dominant peak reflects the radius dependence of the emissivity and the angular dependence of the frequency transfer. Increasing inclination concentrates the azimuthal profile around the approaching side, near $\chi=180^\circ$. In \cref{eq:imaging-photon-momentum,eq:disk-frequency-ratio}, the positive azimuthal photon momentum there increases the received frequency for the chosen rotation. The disk targets also change with inclination, so the azimuthal profile combines this weighting with a change in the sampled radii. At $80^\circ$, the common inner rise near $b_1/M=1$ comes from a first incident crossing in the circular disk, well below either mapped threshold on the screen. Each row has its own display reference. Changes in intensity across inclinations are therefore read from the profiles.

The wormhole excess is confined to the interval above its colored guide and below the gray guide. The mapped thresholds $4.136M$ for C--S and $4.508M$ for C--B follow from \cref{eq:return-window}. On the observer's scale, the far-side potential maximum in C--B is lower than in C--S, as follows from \cref{eq:mapped-potential,eq:thresholds}. It gives C--B the larger mapped critical impact and the narrower return interval. An excess over the seed inside either interval requires a return leg to intersect the emitting part of the C disk. At $17^\circ$, C--S has two radial excess peaks near $b_1/M=4.18$ and $4.56$. These lie within the bands that already illuminate returned crossings in the polar image. At $45^\circ$ its largest radial excess is near $4.52$, whereas C--B is still nearly coincident with the seed. At $80^\circ$ the returned features of C--B become distinct. Its largest sampled radial excess above the seed occurs near $4.595$, while the largest C--S excess is near $4.608$. Their widths and positions depend on the range of azimuths over which the outgoing crossings lie above the ISCO. Over the displayed radial interval at $80^\circ$, the unweighted integral of the C--S excess is about $2.1\%$ of the corresponding C control integral, compared with $0.68\%$ for C--B. The difference between the two wormholes in \cref{eq:image-contrast-common-observer} isolates the effect of the far-side replacement on returned light under the shared illumination prescription.

\begin{figure*}[!t]
 \centering
 \begin{minipage}{\textwidth}
  \centering
  \includegraphics[width=\linewidth]{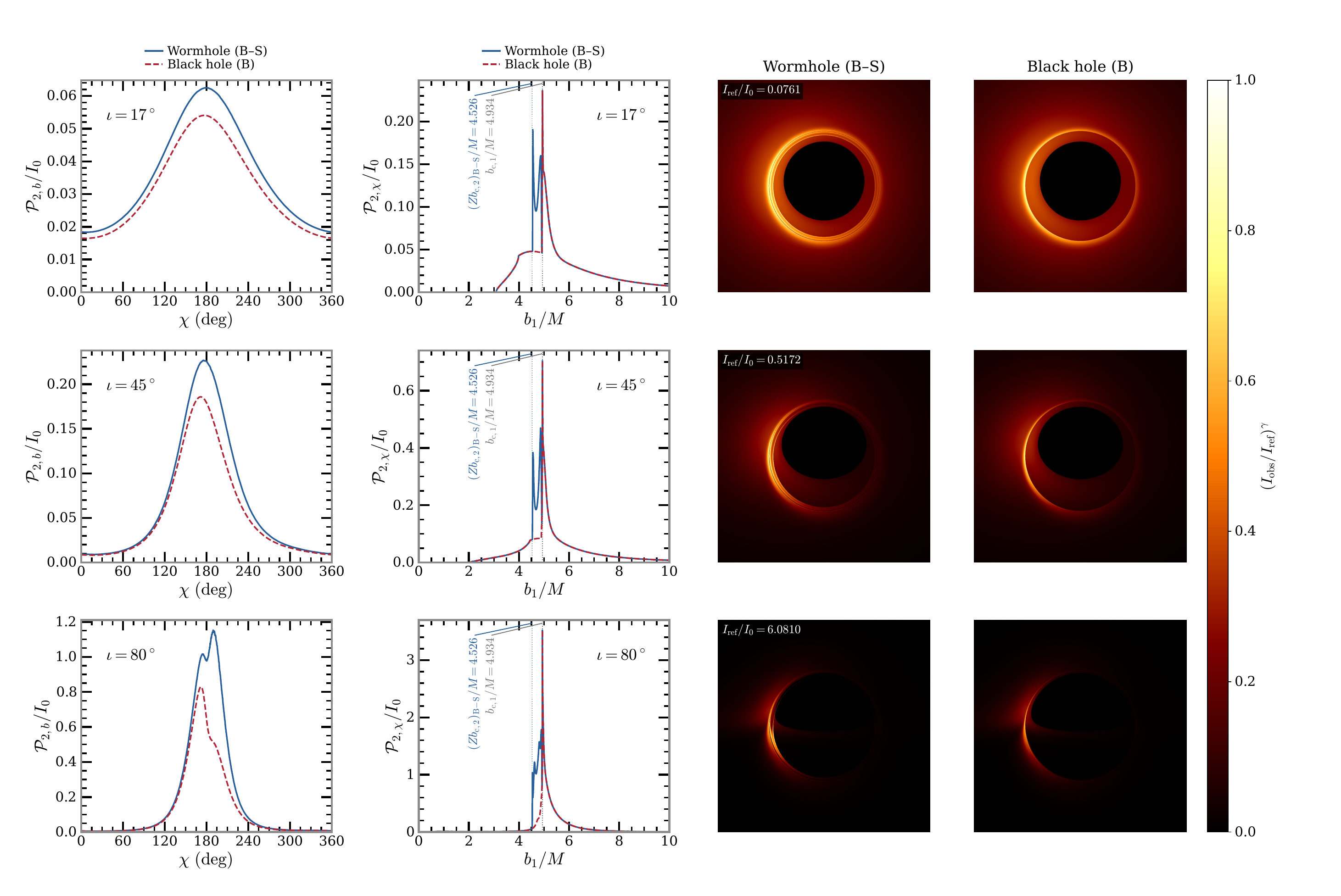}
  \caption{Inclined images and intensity profiles of B--S and the matched B black hole for model 2. The disk on the B exterior starts at $r_{{\rm ph},1}$ and extends to $10^3M$. The angles, impact range, map field, and color normalization follow \cref{fig:inclined-model-one}. The profile ordinates are $\mathcal P_{2,b}/I_0$ and $\mathcal P_{2,\chi}/I_0$. The two maps in each row show B--S and the black hole from left to right. Blue marks $Zb_{{\rm c},2}$ for B--S, and gray marks the common $b_{{\rm c},1}$.}
  \label{fig:inclined-model-two-b}
 \end{minipage}
\end{figure*}

At $b_1/M=4.60$, the polar transfer functions place the third crossing after return below the ISCO in both C pairs. At $\iota=80^\circ$ and $\chi=90^\circ$, the later target of \cref{eq:inclined-disk-target} moves that crossing to $4.98M$ in C--B and $11.66M$ in C--S. Both radii now permit model 1 emission, with the C--B crossing sampling the stronger part of the ISCO profile. The respective intensities at this screen point are $0.183I_0$ and $0.00940I_0$. The larger C--S excess after integration at $80^\circ$ therefore coexists with screen points where C--B is brighter. At the same point, applying the photon-sphere and horizon prescriptions would give $0.0194I_0$ and $0.0747I_0$ for C--B, and $0.0162I_0$ and $0.0522I_0$ for C--S. Both laws admit additional plunging crossings and weight the circular crossing differently. This pointwise comparison complements \cref{fig:face-on-model-two,fig:face-on-model-three}, where the same emission laws already reveal polar returned light. The critical guides stay fixed as the source changes.

\begin{figure*}[!t]
 \centering
 \begin{minipage}{\textwidth}
  \centering
  \includegraphics[width=\linewidth]{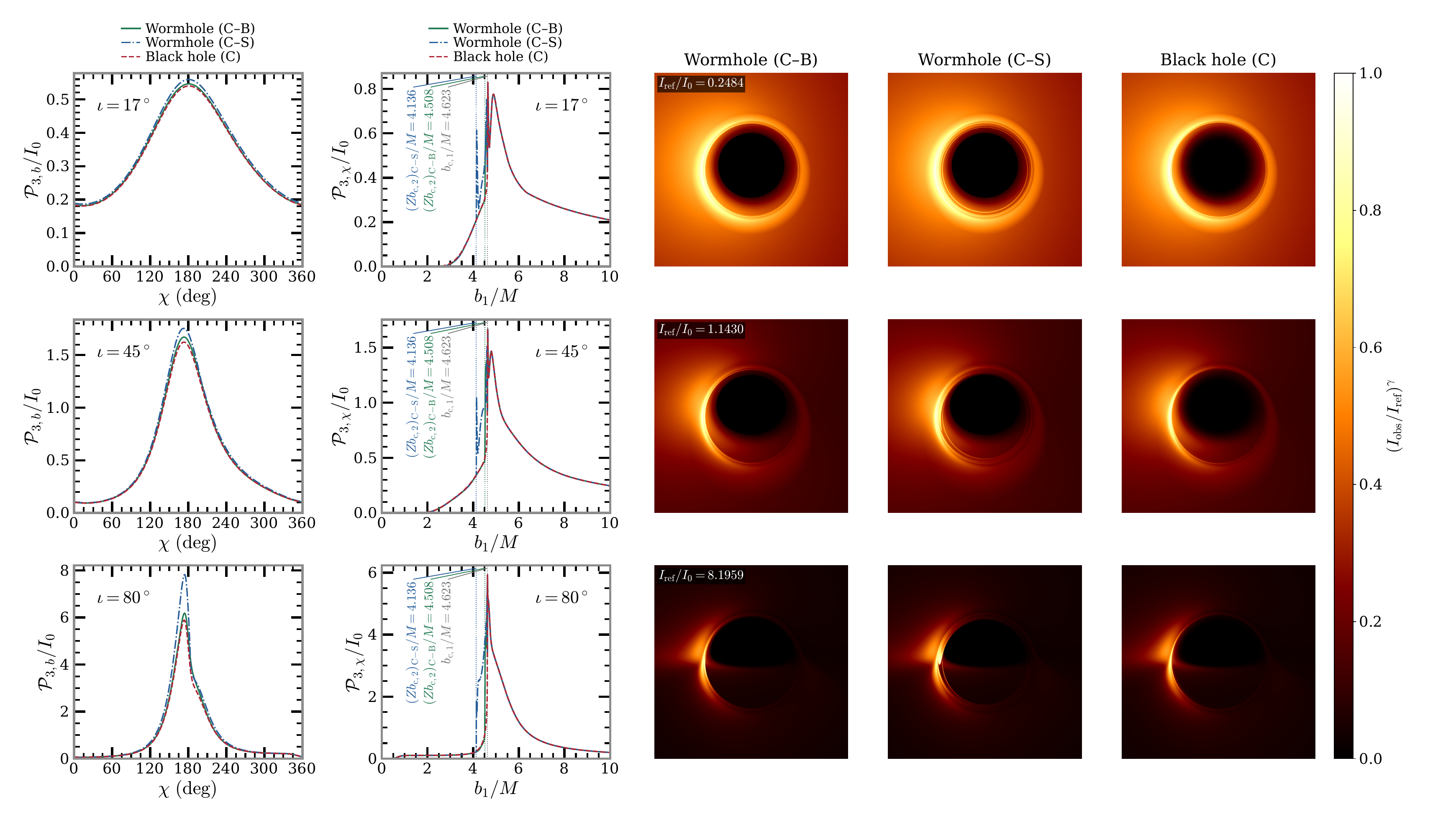}
  \caption{Inclined images and intensity profiles of C--B, C--S, and the matched C black hole for model 3. The disk extends from the throat in the wormholes and from the exterior of the seed horizon in the black hole, with outer edge at $10^3M$. The angles, impact range, map order, and color normalization follow \cref{fig:inclined-model-one}. The profile ordinates are $\mathcal P_{3,b}/I_0$ and $\mathcal P_{3,\chi}/I_0$. The vertical guides retain the critical impacts of the two C wormholes and their common observer exterior.}
  \label{fig:inclined-model-three-c}
 \end{minipage}
\end{figure*}

The inclined string-cloud comparison of Zhong \textit{et al.}~\cite{Zhong2026Asymmetric} exhibits a related effect for their pair regularized on both sides. Their ISCO source yields a returned feature at $80^\circ$ while preserving the dominant peak shared with the seed. Their feature lies near $9.05$ in units of the observer-side length scale of their geometry, with different optical barriers and shell parameters. Here the critical locations instead follow the B and C prescriptions for the running coupling, and the low-inclination C--S excess is already resolved. The recurring feature across the two constructions is the illumination of a geometrically accessible return through a change in viewing angle. Its impact and brightness depend on the retained barriers, the junction and the emission law.

The photon-sphere disk in \cref{fig:inclined-model-two-b} has luminous returned crossings in B--S at all three inclinations. Its largest radial peak stays close to $b_1/M=4.936$, just above the B critical impact $4.934M$. These scattered rays follow the same path in B--S and its control and therefore give the same peak in both. The additional radial structure is confined to $4.526<b_1/M<4.934$, between the mapped Schwarzschild threshold and the B threshold. Within this interval the largest excess over the control shifts from $b_1/M\simeq4.554$ at $17^\circ$ to $4.862$ at $45^\circ$ and $4.810$ at $80^\circ$. Its position depends on the emitting intersections and their frequency weights. At $b_1/M=4.810$ and $(\iota,\chi)=(80^\circ,189.5^\circ)$, the third target after return intersects B at $r_3\simeq2.976M$. This puts it in the luminous plunge just outside the photon sphere at $2.741M$ and gives a contribution of about $2.71I_0$ at that screen point.

The angular profile at $80^\circ$ resolves two B--S maxima near $174^\circ$ and $190^\circ$. The B control is brightest near $172^\circ$. Over $0\leq b_1/M\leq10$, the excess of the unweighted radial integral relative to the B control grows from about $14\%$ to $21\%$ and $47\%$ in order of increasing inclination. These excesses isolate returned emission because the two disks share the photon-sphere cutoff above $R$. Zhong \textit{et al.}~\cite{Zhong2026Asymmetric} also found a growing relative excess and additional angular structure for a photon-sphere disk in their string-cloud geometry. Their optical scales and integration window differ from ours. At the same B observer the excess is weaker for the ISCO law and intermediate for the horizon-normalized law at $80^\circ$ (\cref{fig:inclined-model-one-b,fig:inclined-model-three-b}). The latter comparison also includes the removal of emitting radii below the throat.

The horizon-normalized disk in \cref{fig:inclined-model-three-c} adds emission from closer to the throat in both wormholes. Its matched black-hole control also emits below $R$. At $\iota=17^\circ$, $\chi=180^\circ$, and $b_1/M=3$, the first target of the captured control ray lies at $r_1\simeq2.220M$, inside the radius removed by the junction. The corresponding wormhole rays pass through the throat before reaching the target. The difference from the control thus combines the loss of inner emission with the gain from returned crossings where the return interval is open. The comparison between C--B and C--S still isolates the difference of their returned intensities in \cref{eq:image-contrast-common-observer}.

The largest radial peak remains common to the C geometries at each inclination. It shifts from $b_1/M\simeq4.646$ at $17^\circ$ to $4.630$ at $80^\circ$ and stays above the local critical impact $4.623M$. At $80^\circ$ the largest radial excesses over the control lie near $4.610$ in C--B and $4.614$ in C--S, inside their respective return windows. The two wormholes have their strongest azimuthal emission near $174^\circ$ at this inclination. The maxima of $\mathcal P_{3,b}/I_0$ are about $6.18$ for C--B and $7.83$ for C--S, compared with $5.89$ for the black hole. Their net unweighted profile integrals exceed the control by about $4.7\%$ and $19.5\%$, respectively. The higher C--S integral coexists with brighter C--B pixels, such as at $b_1/M=4.61$ and $\chi=174.25^\circ$, where the returned third crossing lies at $2.975M$ in C--B and $3.303M$ in C--S.

The string-cloud example of Zhong \textit{et al.}~\cite{Zhong2026Asymmetric} also shows that horizon-normalized images depend on both returned light and disk excision. In that example the two wormholes with the same observer exterior reach their dominant angular maxima at different azimuths. Here the two C profiles peak at nearly the same azimuth and differ mainly in the height of the enhancement. Since the local disk and velocity field are common, the second exterior affects this contrast through the matched phase and the associated emitting intersections. For the same C observer, changing from the ISCO law of \cref{fig:inclined-model-one} to the horizon-normalized law moves the largest radial peak closer to the unchanged critical guide. For both C pairs, the photon-sphere law in \cref{fig:inclined-model-two-c} gives larger fractional excesses than the horizon-normalized law at $80^\circ$, with the same critical guides.

\section*{Conclusion}

A transparent throat permits photon return when the barrier on the opposite side is higher than the one on the observer's side, with each maximum taken on its retained exterior and expressed relative to the potential at the throat. A ray can then cross the local barrier, turn in the second exterior and emerge through the throat again. At equal masses and a throat radius of 2.42 times the common geometric mass, this ordering permits return across the positive deformation ranges with seed horizons for C--B, B--S and C--S. The order puts the observer first, with B and C denoting the improved exteriors and S denoting Schwarzschild. The return interval closes in the reverse orientations and in the symmetric Schwarzschild limit.

The running of Newton's coupling changes both the improved potentials and the conversion between impact parameters at the two infinities. At a common positive deformation, the stronger reduction of the coupling in scheme C places its seed photon sphere at a smaller radius than in scheme B. With Schwarzschild on the far side, changing from B to C on the observer's side lowers the mapped far-side threshold through the lapse ratio alone at fixed mass, deformation and throat radius. Replacing the opposite Schwarzschild exterior by B also changes the potential in which the ray turns. Photon return can persist when the observer-side photon sphere is excised and the opposite sphere is retained. In that regime the upper impact threshold is set by a ray grazing the throat, and the far-side angular advance vanishes in the limit as the radial excursion shrinks.

Holding the C exterior, its disk and the viewing angle fixed gives equal intensities from the usual crossings in C--B and C--S. The entire difference between these wormholes comes from the disk crossings after return, whose radii depend on the phase accumulated in the opposite exterior. In a comparison with an isolated black hole, the throat can also remove radii that would have contributed light along captured rays. This loss of inner emission is distinct from the light added by return.

In the bolometric images calculated with the first three crossings and a deformation length of 0.90 times the common geometric mass, emission from plunging gas makes additional crossings after return luminous. Inclination can also bring a returned C--B crossing into the emitting region of a disk truncated at the innermost stable circular orbit. The changed intersection radii and Doppler weights alter the inner brightness while the two optical thresholds remain fixed. A dominant peak made by rays scattered in the common exterior can therefore coincide with the black-hole peak even when returned light produces additional structure at smaller impacts.

Varying the mass ratio in these improved geometries would allow the effect of the running prescription to be compared directly with that of an asymmetry in mass. At fixed emitting exterior, this would locate the transitions where the two effects reinforce each other or reverse the ordering of the matched barriers.

\makeatletter
\patchcmd{\widetext@grid}{\cleaders\box\widetext@top\vskip\dimen@}{}{}{\PackageError{manuscript}{Could not style a wide appendix figure}{}}
\patchcmd{\endwidetext@grid}{\cleaders\box\widetext@bot\vskip\dimen@}{}{}{\PackageError{manuscript}{Could not style a wide appendix figure}{}}
\patchcmd{\widetext@grid}{\vskip10\p@}{\vskip2\p@}{}{}
\patchcmd{\widetext@grid}{\vskip6\p@}{}{}{}
\patchcmd{\endwidetext@grid}{\vskip6\p@}{}{}{}
\patchcmd{\endwidetext@grid}{\vskip8.5\p@}{\vskip4\p@}{}{}
\let\widetext\widetext@grid
\let\endwidetext\endwidetext@grid
\newcommand{\appendixfigurecaption}{\def\@captype{figure}\setlength{\abovecaptionskip}{4pt}}
\makeatother

\appendix
\raggedbottom
\section{Inclined images for complementary emission profiles}\label{app:inclined-disks}

The remaining geometries and emission laws share the masses, throat, deformation, disk outer radius, and viewing angles of \cref{subsec:inclined-model-one}. The integrations in \cref{eq:inclined-image-profiles} use $b_{\max}=10M$. Each row has a common color reference for its maps.

\begin{widetext}
\noindent\begin{minipage}{\linewidth}
\appendixfigurecaption
  \centering
  \includegraphics[width=\linewidth]{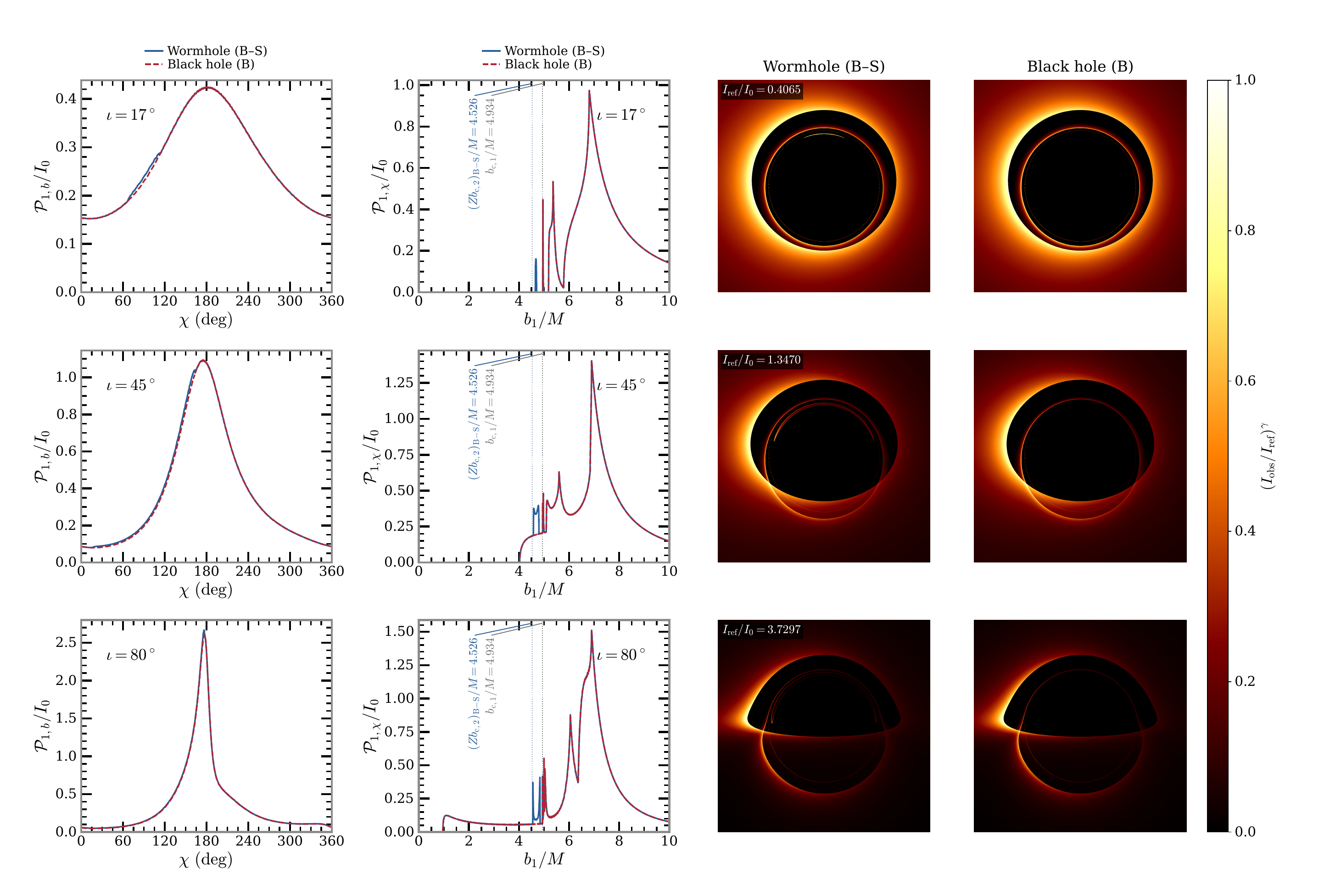}
  \caption{Inclined images and intensity profiles of B--S and the matched B black hole for model 1. The disk begins at the ISCO of B. The first two columns show $\mathcal P_{1,b}/I_0$ and $\mathcal P_{1,\chi}/I_0$. The map order, range, display, and critical guides follow \cref{fig:inclined-model-two-b}.}
  \label{fig:inclined-model-one-b}
\end{minipage}
\end{widetext}

In \cref{fig:inclined-model-one-b}, the B--S radial integral exceeds the B control by about $0.4\%$, $1.5\%$, and $1.0\%$ at $17^\circ$, $45^\circ$, and $80^\circ$, respectively. The excess peaks at the middle inclination of this sequence. Only returned crossings reaching the circular disk contribute to this excess, whose size depends on the azimuths sampled and the associated frequency weights.

The photon-sphere disk in \cref{fig:inclined-model-two-c} illuminates both return windows at all three inclinations. At $80^\circ$, the unweighted radial integrals exceed the C control by about $19\%$ in C--B and $61\%$ in C--S. Since this disk begins outside the throat, the fractional differences measure returned light against the same control. Their size depends on how much of each window intersects luminous gas and on its frequency weight.

\begin{widetext}
\noindent\begin{minipage}{\linewidth}
\appendixfigurecaption
  \centering
  \includegraphics[width=\linewidth]{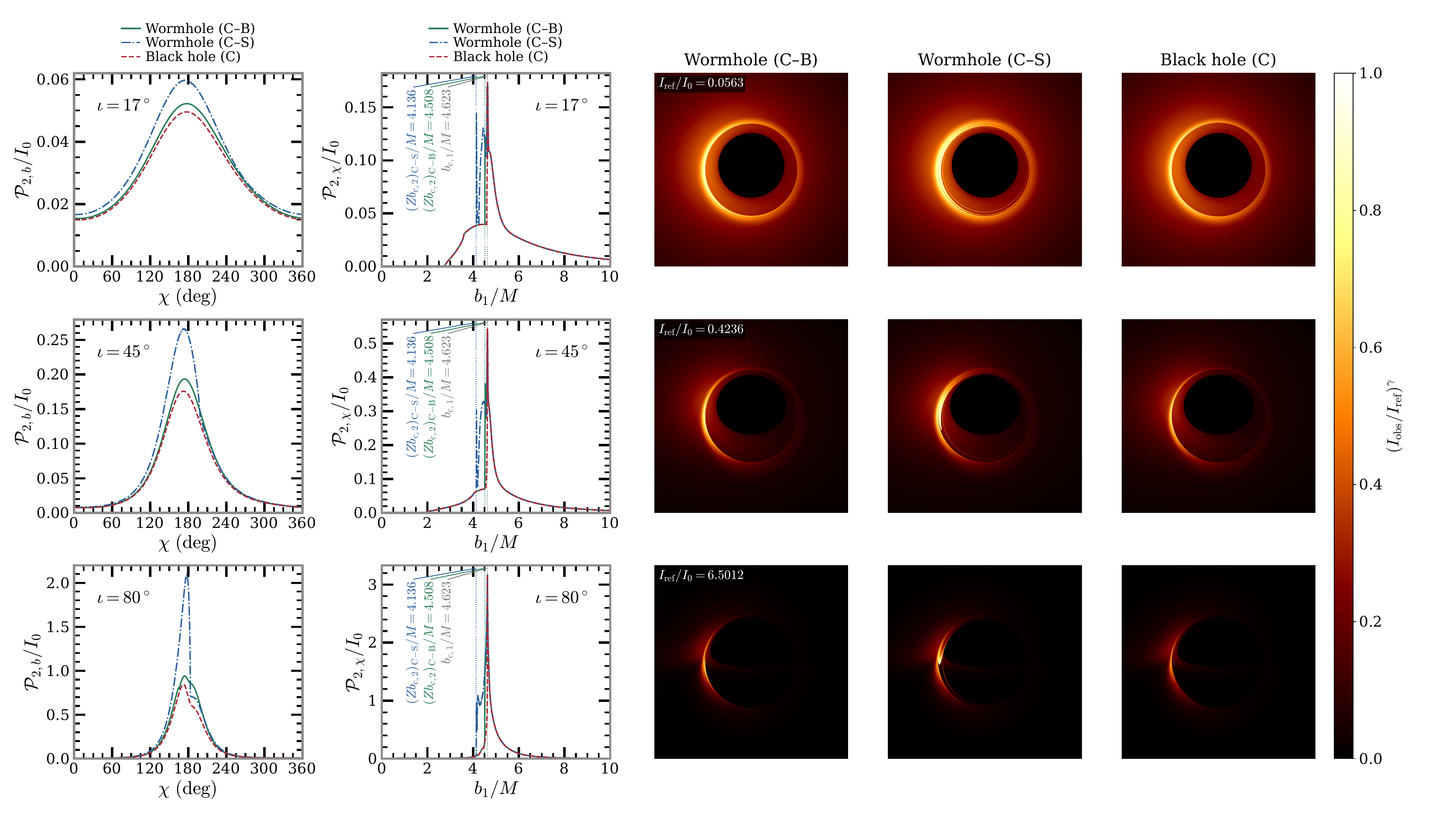}
  \caption{Inclined model 2 for C--B, C--S, and the matched C black hole. The disk begins at the C photon sphere. Profiles show $\mathcal P_{2,b}/I_0$ and $\mathcal P_{2,\chi}/I_0$. Map order and guides follow \cref{fig:inclined-model-one}.}
  \label{fig:inclined-model-two-c}\par\vspace{3pt}
  \centering
  \includegraphics[width=\linewidth]{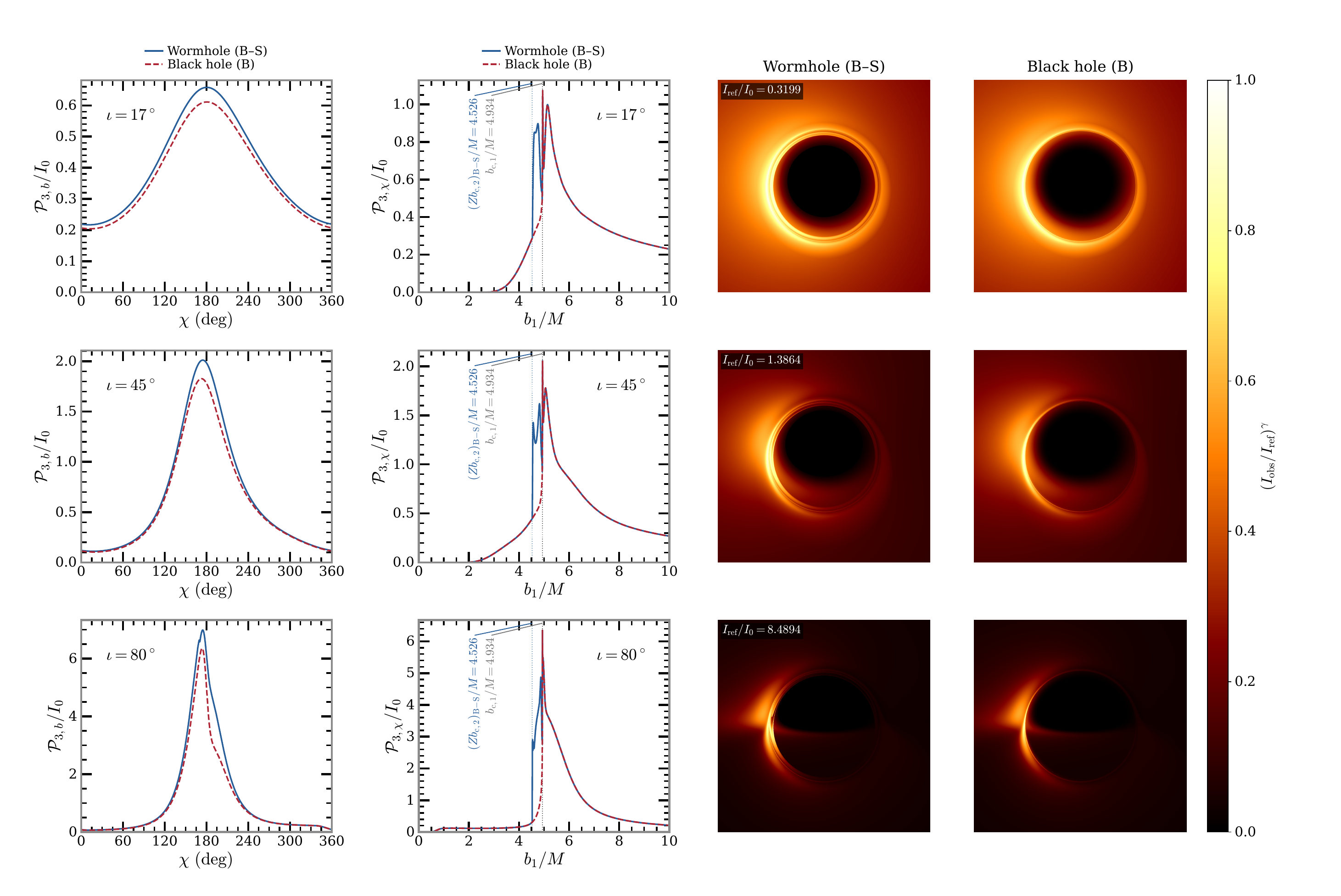}
  \caption{Inclined model 3 for B--S and the matched B black hole. The disk reaches the throat or the seed horizon, respectively. Profiles show $\mathcal P_{3,b}/I_0$ and $\mathcal P_{3,\chi}/I_0$. Map order and guides follow \cref{fig:inclined-model-two-b}.}
  \label{fig:inclined-model-three-b}
\end{minipage}
\end{widetext}

For the horizon-normalized B disk in \cref{fig:inclined-model-three-b}, the difference from the control has contributions of opposite sign. Captured rays in the control can still illuminate the inner disk below the cut, and returned rays add light between the two impact guides in B--S. At $80^\circ$ the net unweighted excess is about $17.5\%$, even though its azimuthal profile reaches a higher absolute peak than the photon-sphere case. The peak and the fractional integral sample different parts of the image.

\begin{acknowledgments}
Edson Otoniel would like to thank Fundação Cearense de Apoio ao Desenvolvimento Científico e Tecnológico through grant BP6-0241-00335.01.00/25.
\end{acknowledgments}

\bibliographystyle{apsrev4-2}
\bibliography{references}

\end{document}